\documentclass[twocolumn]{aastex701}

\usepackage[english]{babel}
\usepackage{fontspec}

\newfontfamily\gurmukhifont[Script=Gurmukhi, Path=./, Extension=.ttf, UprightFont=*-Regular, BoldFont=*-Bold]{NotoSansGurmukhi}

\newcommand{\Gaia}{\textit{Gaia}}

\newcommand{\kpc}{\ensuremath{\rm kpc}}
\newcommand{\kms}{\ensuremath{\rm km\,s^{-1}}}
\newcommand{\Msun}{\ensuremath{\mathrm{M}_{\odot}}}
\newcommand{\masyr}{\ensuremath{\rm mas\,yr^{-1}}}
\newcommand{\secref}[1]{Section~\ref{#1}}
\newcommand{\figref}[1]{Figure~\ref{#1}}
\newcommand{\tabref}[1]{Table~\ref{#1}}

\newcommand{\beasLengthDeg}{\ensuremath{\sim}55}                       
\newcommand{\beasLengthKpc}{\ensuremath{\sim}16}                       
\newcommand{\beasWidthDeg}{\ensuremath{0.76 \pm 0.05}}          
\newcommand{\beasWidthPc}{\ensuremath{230 \pm 15}}              

\newcommand{\beasDM}{\ensuremath{16.18 \pm 0.04}}               
\newcommand{\beasDist}{\ensuremath{17.2 \pm 0.3}}               
\newcommand{\beasAge}{\ensuremath{13.4^{+0.4}_{-0.5}}}          
\newcommand{\beasFeH}{\ensuremath{-1.58^{+0.11}_{-0.12}}}       
\newcommand{\beasMstar}{\ensuremath{(1.7 \pm 0.2) \times 10^4}}   
\newcommand{\beasMtot}{\ensuremath{(1.4 \pm 0.4) \times 10^7}}  

\newcommand{\beasPMphiOne}{\ensuremath{-2.71 \pm 0.02}}                  
\newcommand{\beasPMphiTwo}{\ensuremath{0.08 \pm 0.03}}                  
\newcommand{\beasVhel}{\ensuremath{65 \pm 5}}               
\newcommand{\beasdVdphi}{\ensuremath{-2.6 \pm 0.3}}             
\newcommand{\beasRperi}{\ensuremath{13.7^{+0.4}_{-0.5}}}        
\newcommand{\beasRapo}{\ensuremath{20.5^{+1.1}_{-0.8}}}         
\newcommand{\beasTLMC}{19}                                      
\newcommand{\beasDLMC}{\ensuremath{35.4 \pm 0.2}}               
\newcommand{\beasVrelLMC}{\ensuremath{403^{+3}_{-2}}}           

\newcommand{\beastable}{%
\begin{table}[ht!]
\centering
\caption{Properties of the Beas stream \label{tab:properties}}
\begin{tabular}{@{}lcl@{}}
\hline\hline
Parameter & Value & Unit \\
\hline
Length & \beasLengthDeg & deg \\
 & \beasLengthKpc & kpc \\
Width $\sigma$ & \beasWidthDeg & deg \\
 & \beasWidthPc & pc \\
\noalign{\smallskip}
$(m-M)$ & \beasDM & mag \\
$D_\odot$ & \beasDist & kpc \\
Age & \beasAge & Gyr \\
{[Fe/H]} & \beasFeH & dex \\
$M_{\rm total}$ & \beasMtot & \Msun \\
$M_\star$ & \beasMstar & \Msun \\
\noalign{\smallskip}
$\mu^\star_{\phi_1}$ & \beasPMphiOne & \masyr \\
$\mu^\star_{\phi_2}$ & \beasPMphiTwo & \masyr \\
$v_{\rm hel}$ & \beasVhel & \kms \\
$dv_{\rm hel}/d\phi_1$ & \beasdVdphi & \kms\,deg$^{-1}$ \\
$r_{\rm peri}$ & \beasRperi & \kpc \\
$r_{\rm apo}$ & \beasRapo & \kpc \\
$t_{\rm LMC,min}$ & \beasTLMC & Myr \\
$d_{\rm LMC,min}$ & \beasDLMC & \kpc \\
$v_{\rm rel,LMC}$ & \beasVrelLMC & \kms \\
\hline
\end{tabular}
\par\smallskip
{\footnotesize Notes: Uncertainties are statistical only, except for $M_\star$, which includes the systematic uncertainty from the distance (\secref{sec:properties}). Distance, proper motion, and $v_{\rm hel}$ are given at $\phi_1 = 0$, and $\mu^\star$ is reflex-corrected. Orbital parameters are from the McMillan17 + LMC fit (\secref{sec:models}). $t_{\rm LMC,min}$, $d_{\rm LMC,min}$, and $v_{\rm rel,LMC}$ are the time since, distance at, and relative speed at closest approach to the LMC, and $M_{\rm total}$ is the progenitor mass from the particle spray models.}
\end{table}%
}

\shortauthors{Shipp et al.}
\submitjournal{ApJL}

\begin{document}

\title{Beas ({\gurmukhifont ਬਿਆਸ}): A Stellar Stream Discovered in Gaia DR4}
\shorttitle{The Beas Stream}

\correspondingauthor{Nora Shipp}
\email[show]{nshipp@uw.edu}

\author[orcid=0000-0003-2497-091X,gname=Nora,sname=Shipp]{Nora~Shipp}
\affiliation{Department of Astronomy and DiRAC Institute, University of Washington, Seattle, WA 98195, USA}
\email{nshipp@uw.edu}

\author[orcid=0000-0001-6957-1627,gname=Peter,sname=Ferguson]{Peter~S.~Ferguson}
\affiliation{Department of Astronomy and DiRAC Institute, University of Washington, Seattle, WA 98195, USA}
\email{pferguso@uw.edu}

\author[orcid=0000-0002-8354-7356,gname=Arpit,sname=Arora]{Arpit~Arora}
\affiliation{Department of Astronomy and DiRAC Institute, University of Washington, Seattle, WA 98195, USA}
\email{arora125@sas.upenn.edu}

\author[orcid=0009-0006-9972-6937,gname=Elliott,sname=Burdett]{Elliott~S.~Burdett}
\affiliation{Department of Astronomy and DiRAC Institute, University of Washington, Seattle, WA 98195, USA}
\email{esb30@uw.edu}

\author[orcid=0000-0003-0762-6797,gname=Chin Yi,sname=Tan]{Chin~Yi~Tan}
\affiliation{Department of Astronomy and DiRAC Institute, University of Washington, Seattle, WA 98195, USA}
\email{chinyi@uchicago.edu}

\begin{abstract}
We report the discovery of Beas, a stellar stream in the southern Galactic halo identified with proper motions from \Gaia\ Data Release 4 (DR4) and deep photometry from the third data release of the DECam Local Volume Exploration survey (DELVE DR3). Beas extends $\sim$55 deg across the sky at a nearly constant heliocentric distance of $\sim$17 \kpc. Stars along its track cluster tightly in proper motion, and those selected on proper motion and position alone trace a single old, metal-poor main-sequence turnoff and subgiant branch. This turnoff lies at $g \sim 20$--21, close to the \Gaia\ magnitude limit, and the stream becomes clear only when the DR4 proper motions are combined with the DELVE photometry. A mixture model of the stream and the field gives a summed membership probability of $\sim$1300 stars and a stellar mass of $M_\star \approx 2 \times 10^4 \Msun$ along the detected stream, and suggests that the stream splits into two branches over part of its length. Six members with \Gaia\ DR4 radial velocities show a coherent velocity gradient along the stream. An orbit fit to the stream has a pericenter of $\sim$14 \kpc\ and an apocenter of $\sim$21 \kpc, and particle spray models that reproduce the width of the stream require a progenitor mass of $\sim$$10^{7}$ \Msun, which suggests a dwarf galaxy progenitor, although spectroscopy will be needed to confirm its nature. Beas suggests that more streams remain to be found in \Gaia\ DR4 in regions crowded by the halo foreground and other known streams.
\end{abstract}


\section{Introduction} \label{sec:intro}

Stellar streams form through the tidal disruption of globular clusters and dwarf galaxies by the Milky Way, and they trace both the assembly history of our Galaxy \citep{Johnston:1998,Bullock:2005,Bell:2008} and the distribution of its dark matter \citep[for reviews, see][]{Newberg:2016,Bonaca:2025}. Because their orbits depend on the Galactic potential, streams have been used to measure the mass and shape of the Milky Way's dark matter halo \citep[e.g.,][]{Johnston:1999,Koposov:2010,Law:2010,Bovy:2016,Ibata:2024}. Streams are also sensitive to substructure in the Milky Way, from low-mass dark subhalos \citep[e.g.,][]{Ibata:2002,Johnston:2002,Erkal:2016,Bonaca:2019} to the LMC \citep[e.g.,][]{Erkal:2019,Vasiliev:2021,Shipp:2021}.

Many of the first stellar streams were identified in wide-field photometric surveys, including SDSS \citep{York:2000}, VST ATLAS \citep{Shanks:2015}, Pan-STARRS1 \citep{Chambers:2016}, and DES \citep{DES:2016}, with color--magnitude filters tuned to old, metal-poor populations \citep[e.g.,][]{Odenkirchen:2001,Belokurov:2006,Grillmair:2006,Koposov:2014,Bernard:2016,Shipp:2018}. \Gaia\ proper motions \citep{Gaia:2016,Gaia:2018} have since driven most discoveries through searches in phase space \citep[e.g.,][]{Malhan:2018b,Ibata:2021}, bringing the number of known Milky Way streams to more than a hundred \citep{Mateu:2023,Bonaca:2025}. They also separate members of known streams from the halo foreground \citep{Price-Whelan:2018,Koposov:2019,Shipp:2019}.

Proper motion searches are limited by the depth and astrometric precision of \Gaia. Beyond $\sim$15 \kpc, the main-sequence turnoff of an old population is fainter than $G \approx 19.5$, where DR3 proper motion uncertainties reach $\sim$0.5 \masyr\ \citep{Lindegren:2021}, several times the intrinsic proper motion spread of a stream ($\lesssim$0.1 \masyr). Distant streams with few giant stars are therefore difficult to find in DR3, and the faintest fall below the surface brightness limits of photometric searches. \Gaia\ DR4 \citep{Gaia:2026} nearly doubles the observational baseline of DR3 and reduces proper motion uncertainties at $G = 20$ by a factor of $\sim$3, to $\sim$0.2 \masyr. Combined with deep DECam photometry from DELVE \citep{Drlica-Wagner:2021}, these proper motions can separate the turnoff of a distant stream from the halo foreground.

In this Letter, we report the discovery of Beas (pronounced ``bee-AS''),\footnote{The Indus, Jhelum, Chenab, and Ravi streams discovered in DES were named after the Indus River and its tributaries \citep{Shipp:2018}, and the Sutlej stream was later named after the remaining main tributary of the Indus \citep[][see also \citealt{Burdett:2026}]{Nidever:2024}. The Beas rises in Himachal Pradesh and joins the Sutlej in Punjab. With it, all five rivers of Punjab, the ``land of five rivers,'' now have streams named after them.} a stellar stream at a heliocentric distance of $\sim$17 \kpc\ that extends $\sim$55 deg across the southern sky. Beas is diffuse and overlaps on the sky with several known streams and with the Eridanus--Phoenix overdensity \citep[EriPhe;][]{Li:2016}, so it is difficult to isolate in DELVE photometry alone. The DR4 proper motions separate it from both the halo foreground and these neighboring streams. We describe the data in \secref{sec:data} and the discovery and selection of the stream in \secref{sec:detection}. We measure its properties in \secref{sec:properties}, model its orbit and progenitor in \secref{sec:models}, and compare it with nearby structures in \secref{sec:discussion}.

\section{Data} \label{sec:data}

\subsection{Gaia DR4} \label{subsec:gaia}

We use astrometry from \Gaia\ DR4 \citep{Gaia:2026}, which is based on 66 months of observations (2014 July 25 to 2020 January 20), compared to 34 months for DR3 \citep{Gaia:2023}, with a reference epoch of J2017.5. The main \texttt{gaia\_source} table contains $\sim$2.0 billion sources with high-quality astrometry and photometry, and in the region studied here the median formal proper motion uncertainty is $\sim$0.13 \masyr\ at $G = 20$ and $\sim$0.8 \masyr\ at $G = 21$. We use a HATS-formatted copy of the catalog \citep{Caplar:2025}, and from \texttt{gaia\_source} we take the proper motions, parallaxes, their uncertainties, and the renormalized unit weight error (\texttt{ruwe}). We do not apply the \texttt{unreliable\_astrometry} flag, which affects only $\sim$2\% of the candidate members.

\subsection{DELVE DR3} \label{subsec:delve}

We combine the \Gaia\ astrometry with precise photometry from DELVE DR3 \citep{Drlica-Wagner:2021}, which reaches a ${10}\sigma$ point-source depth of $g = {24.2}$ mag \citep{Tan:2026a}. DELVE merges new imaging from the Dark Energy Camera \citep[DECam;][]{Flaugher:2015} on the Blanco 4-m Telescope with archival DECam data across the southern sky at high Galactic latitude. The images are reduced with the DES Data Management pipeline \citep{Morganson:2018}, and within the DES footprint the DELVE DR3 Gold catalog (Drlica-Wagner et al., in preparation) includes the DES Year 6 Gold catalog \citep[see also \citealt{Tan:2026a,Tan:2026b}]{Bechtol:2025}. We use $g$- and $r$-band PSF magnitudes from the \texttt{PSF\_\allowbreak MAG\_\allowbreak APER\_\allowbreak 8\_\allowbreak \{G,R\}\_\allowbreak CORRECTED} columns, corrected for Galactic extinction using the dust map of \citet{Schlegel:1998}. Hereafter, we refer to these dereddened magnitudes as $g$ and $r$.

\subsection{Stellar Sample} \label{subsec:sample}

Starting from DELVE DR3 objects classified as stars (\texttt{EXT\_XGB} $\leq 1$) with \texttt{FLAGS\_GOLD} $= 0$ and \texttt{FLAGS\_FOREGROUND} $= 0$ over $-73^\circ \lesssim \alpha \lesssim 65^\circ$ and $-75^\circ \lesssim \delta \lesssim -28^\circ$, we keep only those with a \Gaia\ DR4 match within $1\arcsec$. We then require $\texttt{ruwe} < 1.4$ \citep{Lindegren:2021}, proper motion uncertainties below 0.6
  \masyr\ in both components, and $17 < g < 21.5$, where the faint limit is set by the depth of \Gaia. In practice, the proper motion cut removes few stars brighter than $G \approx 20.75$ (91\% of sources pass at $G = 20.75$) and most stars fainter than $G \approx 21$ (22\% pass at $G = 21.0$). To remove nearby foreground stars with measurable parallaxes, we also require $\varpi - 2\sigma_{\varpi} < 0.1$ mas, which retains stars at the distance of Beas ($\varpi \approx 0.06$ mas). The final sample contains $5.41 \times 10^6$ stars. For the mixture model
  (\secref{sec:properties}), we add stars with $12.5 < g < 17$ from the same catalog and with the same quality cuts, so that the brightest giants and horizontal branch stars are included. The foreground mask around Achernar removes a circular region of radius $\sim$1.6 deg centered on the star, at $(\alpha, \delta) \approx (24.4^\circ, -57.2^\circ)$, close to the stream track.

\section{Discovery and Selection} \label{sec:detection}

\begin{figure*}[ht!]
\centering
\includegraphics[width=\textwidth]{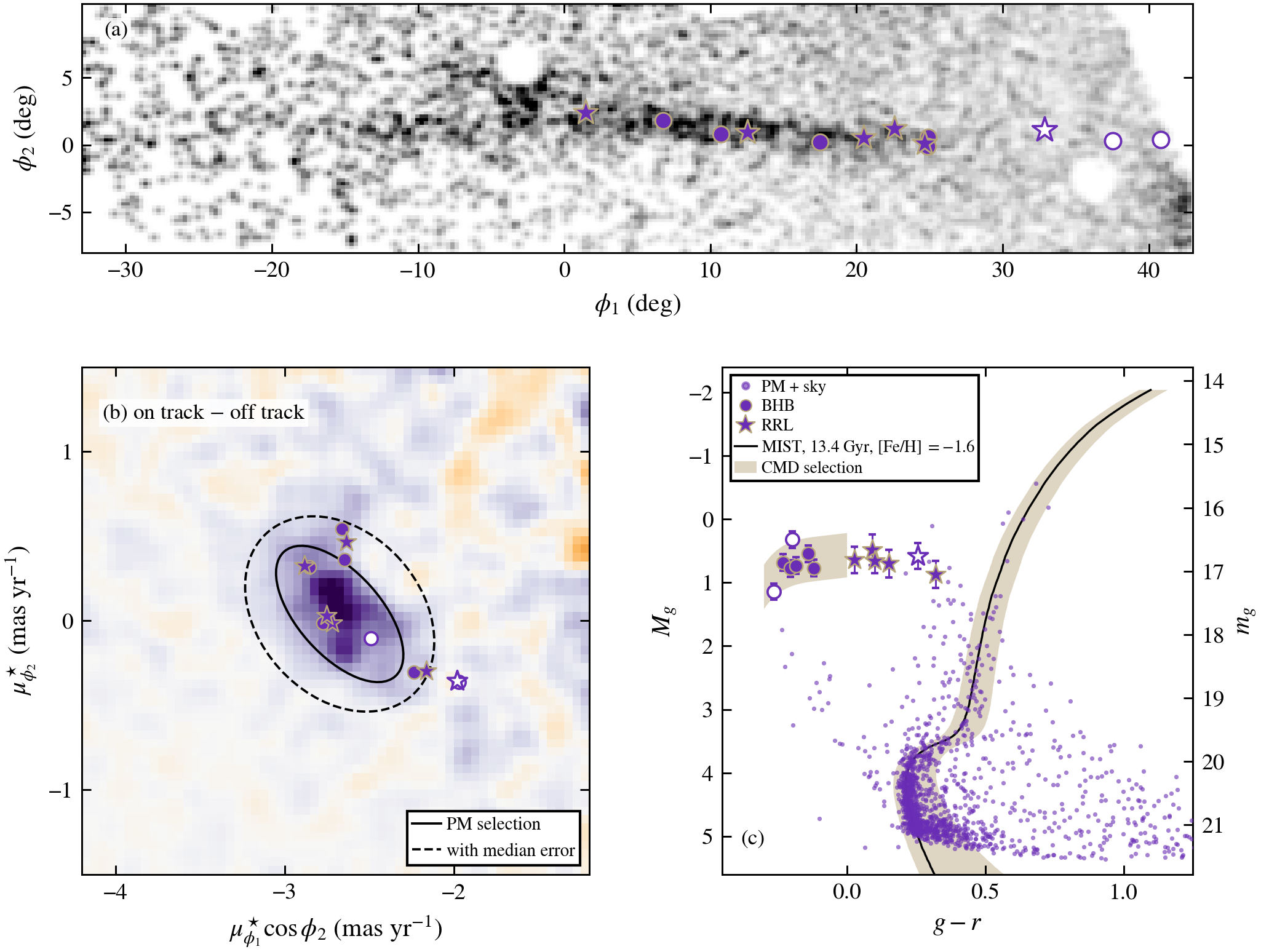}
\caption{Detection of Beas. (a) Density of stars passing the color--magnitude and proper motion selections in the stream frame. The map is smoothed with a Gaussian kernel of 0.8 pixels and normalized by the total stellar density in each column of $\phi_1$. The stream branches at $\phi_1 \approx 7^\circ$. 
(b) Proper motions of stars within $1^\circ$ of the stream track in the 
stream coordinate frame that satisfy the color--magnitude 
selection. The colormap shows the difference in stellar density 
between the on-track and off-track regions; a compact purple overdensity can be seen at the center corresponding to the stream signal. The ellipses mark the proper motion selection for a star with no measurement uncertainty (solid) and with the median \Gaia \ uncertainty (dashed). 
(c) Color--magnitude diagram, in absolute magnitude $M_g = g - (m-M)$ along the distance track, of the stars selected on proper motion and sky position alone. The line is the best-fit MIST isochrone, and the shaded region shows our selection, including the blue horizontal branch (BHB) locus of \citet{Bystrom:2025}. 
In all panels, circles are BHB stars and star symbols are RRL stars (\secref{sec:properties}); open symbols are candidates beyond the detected region. \label{fig:detection}}
\end{figure*}

We discovered Beas in \Gaia\ DR4 and DELVE DR3 with a matched filter \citep[e.g.][]{Rockosi:2002, Shipp:2018} that combines cuts in sky position, proper motion, and color--magnitude space.

On the sky, we use a great-circle frame $(\phi_1, \phi_2)$ aligned with the stream, defined by the great circle through the endpoints $(\alpha, \delta) = (40^\circ, -35^\circ)$ and $(323^\circ, -61.7^\circ)$ \citep[constructed with \texttt{gala};][]{Price-Whelan:2017}, with pole at $(\alpha, \delta) = (151.87^\circ, -28.01^\circ)$, origin at $(13.48^\circ, -54.57^\circ)$, and rotation matrix
\begin{equation}
R = \left( \begin{array}{rrr} 0.563788 & 0.135172 & -0.814783 \\ -0.275647 & -0.899157 & -0.339904 \\ -0.778564 & 0.416226 & -0.469674 \end{array} \right)
\end{equation} 

\begin{figure*}[ht!]
\centering
\includegraphics[width=\textwidth]{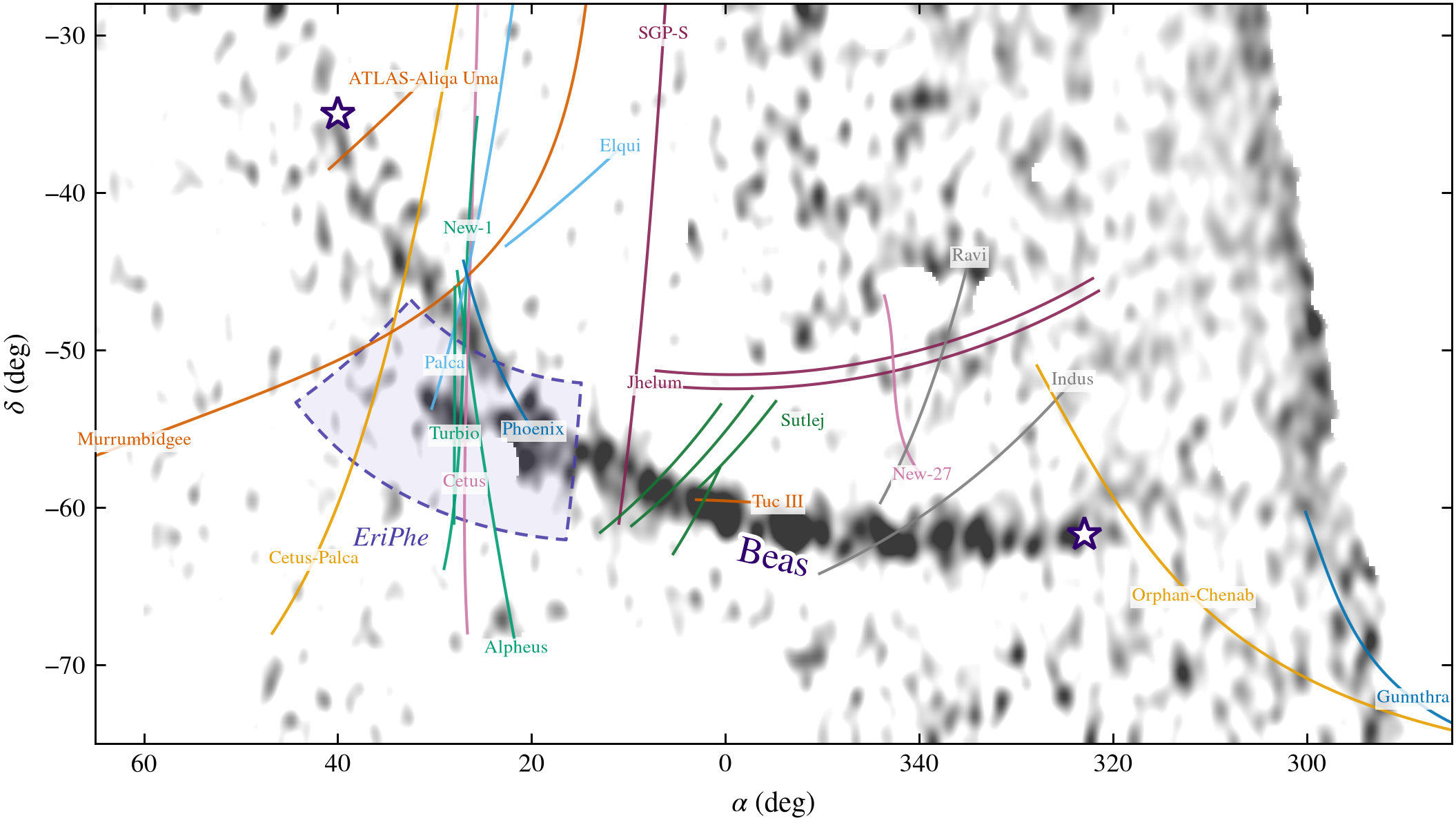}
\caption{Density of DELVE DR3 $\times$ \Gaia\ DR4 stars that pass the color--magnitude and proper motion selections for Beas (\secref{sec:detection}), in equatorial coordinates. The map is smoothed and divided by a smooth background. Colored lines show known streams from \texttt{galstreams} \citep{Mateu:2023}, together with the Sutlej segments of \citet{Burdett:2026}, and the shaded region marks the approximate extent of the EriPhe overdensity \citep{Li:2016}. Open stars mark the endpoints that define the stream frame, and the lower branch of Beas extends to the northern endpoint at $(\alpha, \delta) \approx (40^\circ, -35^\circ)$. \label{fig:skymap}}
\end{figure*}

\figref{fig:detection} shows Beas in each of the three selections, with the other two cuts applied. In sky position (\figref{fig:detection}a), stars passing the proper motion and color--magnitude cuts trace a long stream from $(\alpha, \delta) \approx (25.1^\circ, -51.0^\circ)$ to $(316.7^\circ, -61.4^\circ)$ (see also \figref{fig:skymap}). Near $\phi_1 \approx 7^\circ$ the stream branches: the upper branch rises to $\phi_2 \approx 5.5^\circ$ at $\phi_1 \approx -9.5^\circ$, while the lower branch continues near $\phi_2 \approx 1^\circ$ for a further $\sim$19 deg beyond $\phi_1 = -8^\circ$, to the end of the stream at $\phi_1 \approx -27^\circ$. In proper motion (\figref{fig:detection}b), the on-track minus off-track distribution of stars passing the color--magnitude cut has a single compact peak at $(\mu^\star_{\phi_1}, \mu^\star_{\phi_2}) \approx (-2.7, 0.0)$ \masyr. Throughout, $\mu^\star$ denotes proper motions corrected for the solar reflex motion at the distance of the stream, assuming the Galactocentric frame parameters of \texttt{astropy} v4.0 \citep{Gravity:2018,Drimmel:2018,Bennett:2019}, while $\mu$ without a star denotes the observed values. In color--magnitude space (\figref{fig:detection}c), we see a single stellar population following a narrow main-sequence turnoff and subgiant branch along the isochrone, together with a sparse giant and horizontal branch.

Where appropriate, the cuts are as follows. On the sky (panels b and c), we keep stars within $1^\circ$ of the stream track over $-8^\circ < \phi_1 < 30^\circ$. In proper motion (panels a and c), we keep stars within a fixed ellipse centered on $(\mu^\star_{\phi_1}, \mu^\star_{\phi_2}) = (-2.68, 0.04)$ \masyr, with semi-axes of 0.49 and 0.25 \masyr, tilted by $42^\circ$ from the $\mu^\star_{\phi_2}$ axis and broadened by each star's proper motion uncertainty. In color--magnitude space (panels a and b), we keep stars consistent with a 13.4 Gyr, [Fe/H] $= -1.6$ MIST isochrone \citep{Dotter:2016,Choi:2016} at a distance modulus of $(m-M) = 16.18$ (17.2 \kpc; \secref{sec:properties}), or within 0.35 mag of the blue horizontal branch locus of \citet{Bystrom:2025} for $-0.30 < g - r < 0.00$.

\section{Stream Properties} \label{sec:properties}

\begin{figure*}[ht!]
\centering
\includegraphics[width=\textwidth]{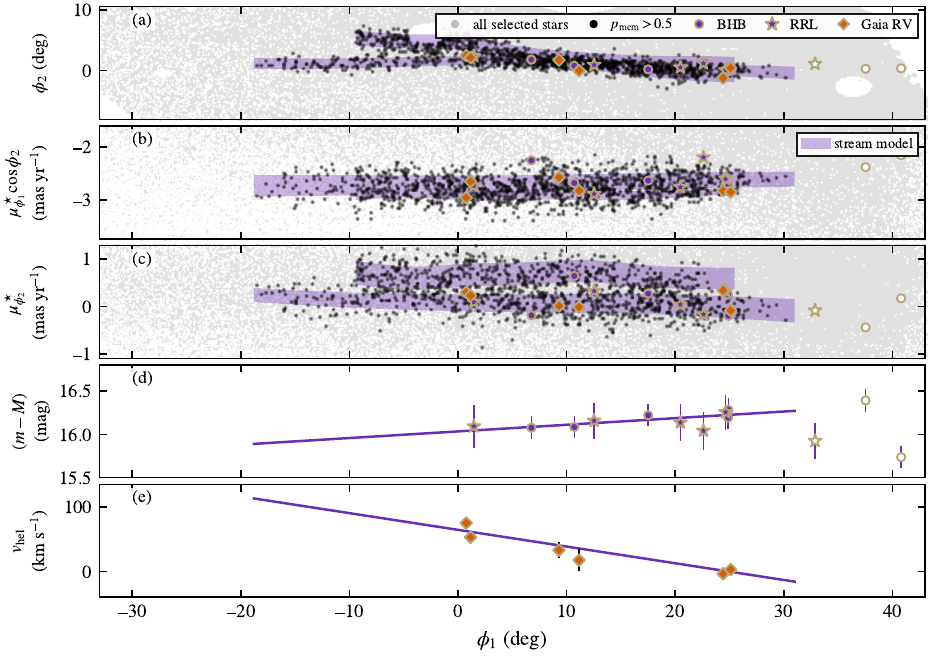}
\caption{Mixture-model fit to Beas as a function of $\phi_1$. Light gray points are all stars passing the color--magnitude and proper motion selection of the fit, over the area of \figref{fig:detection}a. 
Black points are stars with $p_{\rm mem} > 0.5$. 
BHB stars (circles), RRL stars (stars), and stars with \Gaia\ DR4 RVS velocities (diamonds) are overplotted, with open symbols for candidates beyond the detected region. 
Purple bands show the main stream and the upper branch, with the upper branch drawn only at $\phi_1 > -9.5^\circ$. The model and the members are shown over $-19^\circ < \phi_1 < 31^\circ$. (a) $\phi_2$, with each fitted track $\pm w$ shaded. (b, c) Reflex-corrected proper motions, with each fitted proper motion track $\pm$ the fitted dispersion shaded. The model is fit to the observed proper motions, and the correction is applied for display at the distance of the stream track. (d) Distance moduli of the BHB and RRL stars, with a weighted linear fit to the core members (filled symbols). (e) Heliocentric line-of-sight velocities from \Gaia\ DR4, with the best-fit linear gradient. \label{fig:tracks}}
\end{figure*}

To obtain a more quantitative and nuanced view of this stream and its membership, we also fit a spline-based mixture model of stream and field populations \citep{Koposov:2019,Tavangar:2022,Patrick:2022} to stars passing the color--magnitude selection, with separate components for the main stream and the upper branch. We fit stars within $-21^\circ < \phi_1 < 31^\circ$ and $-4.5^\circ < \phi_2 < 10.5^\circ$, and allow the upper-branch component over $-9.5^\circ < \phi_1 < 22.5^\circ$. Each stream component has an on-sky track, width, proper motion track, and intrinsic proper motion covariance that vary smoothly with $\phi_1$. The background is described by a smooth density in $\phi_2$ and a Gaussian mixture in proper motion. \figref{fig:tracks} shows the fitted model, and \tabref{tab:properties} summarizes the properties of the stream. The summed membership probability is $\sum p_{\rm mem} = 1280 \pm 27$, of which 572 are in the upper branch. Compared with a single stream component, the two-component model is preferred by the Akaike information criterion ($\Delta{\rm AIC} = -157$) but not by the Bayesian information criterion ($\Delta{\rm BIC} = +75$). The member catalog, polynomial fits to the stream tracks, and the definition of the stream frame are available on Zenodo.\footnote{\url{https://doi.org/10.5281/zenodo.24774191}}

Members of the main stream ($p_{\rm mem} > 0.5$) extend over $-19^\circ < \phi_1 < 31^\circ$, nearly the full range of the fit. Including the lower branch (\figref{fig:skymap}), Beas spans \beasLengthDeg\ deg (\beasLengthKpc\ \kpc) between the endpoints of the stream frame. Fitting a Gaussian on a linear background to the distribution of $\phi_2$ offsets from the track gives a width of $\sigma = \beasWidthDeg$ deg, or \beasWidthPc\ pc at the distance of the stream, consistent with the width of $w = 0.75 \pm 0.06$ deg at $\phi_1 = 0$ from the mixture model. The upper branch separates from the main stream at $\phi_1 \approx 7^\circ$ and rises to $\phi_2 \approx 5.5^\circ$ at $\phi_1 \approx -9.5^\circ$, with a proper motion that differs from that of the main stream by $\sim$0.5 \masyr\ in $\mu_{\phi_2}$. At $\phi_1 > 7^\circ$, the upper-branch component continues along the main stream as a broader population ($w \approx 1.3$--1.9 deg) with the same proper motion offset, overlapping the main stream on the sky. We consider it likely to be part of Beas and leave its further characterization to future work. Three horizontal branch stars beyond the detected region, at $\phi_1 \approx 33^\circ$, $38^\circ$, and $41^\circ$, lie on the sky track but narrowly fail the proper motion or distance cuts, which rely on tracks extrapolated beyond the members. These stars may trace extensions of Beas.

We rely on horizontal branch stars as an independent measure of the distance. We select blue horizontal branch (BHB) candidates with $14 < g < 19$ from the selection of \secref{sec:detection}, with distances from the absolute magnitude relation of \citet{Bystrom:2025}
(valid for $-0.30 < g - r < 0.00$, scatter 0.13 mag), and RR Lyrae (RRL) candidates from the catalog of \citet{Li:2023}, which provides distances and photometric metallicities for the \Gaia\ DR3 RR Lyrae sample \citep{Clementini:2023}. Requiring
candidates to lie within 1 deg of the sky track, within 0.35 mag of the stream distance, and on the proper motion track (reflex-corrected at each star's own distance), we identify five BHB and five RRL members (\figref{fig:tracks}). The RRL members
have a mean photometric metallicity of [Fe/H] $= -1.76$ \citep{Li:2023}.

We fit the distance, age, and metallicity of the stream by comparing MIST isochrones \citep{Dotter:2016,Choi:2016} with the background-subtracted color--magnitude diagram of stars on the proper motion and sky tracks, with Gaussian priors from the
RRL members on the metallicity ([Fe/H] $= -1.76 \pm 0.15$) and distance ($(m-M) = 16.10 \pm 0.05$), and on a color offset that accounts for the DELVE calibration. We find $(m-M) = \beasDM$ ($D_\odot = \beasDist$ \kpc), an age of \beasAge\ Gyr, and
[Fe/H] $= \beasFeH$, where the metallicity is set mainly by the priors because it is degenerate with a color offset. Because the \Gaia\ limit falls near the turnoff, we adopt a systematic uncertainty of 0.1 mag on the distance, in addition to
$\sim$0.1 mag from the choice of isochrone \citep{Cerny:2023}. We find no significant distance gradient along the stream: a weighted linear fit to the core horizontal branch members gives $d(m-M)/d\phi_1 = 0.008 \pm 0.007$ mag\,deg$^{-1}$ (\figref{fig:tracks}d).

At $\phi_1 = 0$, the reflex-corrected proper motion of the stream is $(\mu^\star_{\phi_1}, \mu^\star_{\phi_2}) = (\beasPMphiOne, \beasPMphiTwo)$ \masyr, corresponding to an observed proper motion of $(\mu_{\phi_1}, \mu_{\phi_2}) = (-2.92, 2.79)$ \masyr, or $(\mu_\alpha \cos\delta, \mu_\delta) = (4.0, -0.5)$ \masyr\ in equatorial coordinates, and a tangential velocity of $\sim$220 \kms. The ratio $\mu^\star_{\phi_2}/\mu^\star_{\phi_1} = -0.03$ differs from the slope of the track on the sky, $d\phi_2/d\phi_1 = 0.02$, corresponding to a misalignment of $\sim$3$^\circ$ between the motion of the stream and its track, which could be due to the influence of the LMC \citep{Erkal:2019,Shipp:2019,Shipp:2021}. At $\phi_1 = 0$, the mixture model returns a proper motion dispersion ellipse with major and minor axes of 0.22 and 0.12 \masyr, but its major axis lies within $\sim$15--40$^\circ$ of the direction of the solar reflex motion along the stream, and the dispersion is dominated by the faintest stars, which suggests residual contamination or unmodeled uncertainties near the \Gaia\ limit. For $19.5 < g < 20.8$, we find $\sigma_{\mu_{\phi_1}} = 0.15 \pm 0.04$ \masyr\ ($12 \pm 3$ \kms), which we take as an upper limit on the intrinsic dispersion.

Six of the brightest candidates have line-of-sight velocities from the \Gaia\ DR4 Radial Velocity Spectrometer (RVS). These velocities form a coherent sequence along the stream, decreasing from $v_{\rm hel} \approx 75$ \kms\ at $\phi_1 \approx 1^\circ$ to $\approx 0$ \kms\ at $\phi_1 \approx 25^\circ$, and are well described by a linear gradient of $dv_{\rm hel}/d\phi_1 = \beasdVdphi$ \kms\,deg$^{-1}$, with $v_{\rm hel} = \beasVhel$ \kms\ at $\phi_1 = 0$.

We estimate the stellar mass of Beas from the summed membership probabilities of the mixture model. Using \texttt{ugali} \citep{Bechtol:2015}, we sample the best-fit isochrone with a \citet{Chabrier:2003} initial mass function above 0.1\,\Msun\ and compute the fraction of stars that would pass our selection, including the \Gaia\ detection efficiency, which we measure from the fraction of DELVE stars on the stream locus with a \Gaia\ match that passes our quality cuts. Only $\sim$2\% of the stars are observable, which gives a stellar mass of $M_\star = \beasMstar\,\Msun$ within $-21^\circ < \phi_1 < 31^\circ$. The uncertainty is dominated by the distance modulus, which sets how much of the main sequence lies above the \Gaia\ limit. Because this estimate includes only the detected portion of the stream, it is a lower limit on the stellar mass of the progenitor.

\beastable

\section{Orbit and Progenitor} \label{sec:models}

We fit an orbit to the stream track and then generate particle spray models along it to estimate the progenitor mass. Both steps use the \citet{McMillan:2017} Milky Way potential (hereafter McMillan17) with a moving LMC, evaluated with \texttt{Agama} \citep{Vasiliev:2019}. The LMC is a truncated NFW halo with a mass of $1.5 \times 10^{11}\,\Msun$ and a scale radius of 10.8\,\kpc\ \citep{Vasiliev:2021}. It moves on a precomputed orbit, and we include the reflex acceleration of the Milky Way toward it.

We parameterize the orbit by the stream position and velocity at $\phi_1 \approx 12^\circ$ and fit it to the main stream component of the mixture model (\secref{sec:properties}). The fit uses the $\phi_2$ and proper motion tracks, with the covariance between track points taken from the mixture-model posterior. It also includes the distances of the ten horizontal branch members and the six \Gaia\ DR4 radial velocities. We fit an additional scatter in every observable except distance to absorb structure that a single orbit cannot reproduce, and sample the posterior with \texttt{emcee} \citep{Foreman-Mackey:2013}.

The orbit reproduces both proper motion tracks and the horizontal branch distances. The $\phi_2$ track is fit less well. Over the range where the upper branch separates from and then overlaps the main stream, the main-stream track arcs by $\sim$1\,deg, and no single orbit follows this arc. We attribute the mismatch to the forking of the stream. The two radial velocity members at $\phi_1 \approx 25^\circ$ also lie below the orbit. We therefore treat this orbit as approximate, and leave a more detailed dynamical model that includes both branches to future work. The orbit has a pericenter of \beasRperi\,\kpc, an apocenter of \beasRapo\,\kpc, and an eccentricity of 0.20. Beas passed closest to the LMC \beasTLMC\,Myr ago, at a distance of \beasDLMC\,\kpc\ and a relative speed of \beasVrelLMC\,\kms, comparable to other streams in the region \citep{Shipp:2021}.

To constrain the progenitor mass, we generate particle spray models \citep{Chen:2025} with \texttt{nbody\_streams} \citep{Arora:2026}, in which stars leave a progenitor on the orbit through its two Lagrange points. Each model has a fixed progenitor mass between $4 \times 10^{6}$ and $4 \times 10^{7}\,\Msun$ and releases 2000 particles at a uniform rate over the last 0.75\,Gyr, long enough for the stream to span the observed extent. We repeat the models on the best-fit orbit and ten posterior orbits, with the progenitor at $\phi_1 \approx 12^\circ$ and $\pm10^\circ$ from it. Matching the model width over $-2.5^\circ < \phi_1 < 25^\circ$ to the mean width of the main stream component there, $0.76 \pm 0.04$\,deg, gives a progenitor mass of $M_{\rm total} = \beasMtot\,\Msun$. The uncertainty combines the width uncertainty with the spread among orbits and progenitor positions.

\section{Discussion and Summary} \label{sec:discussion}

We have discovered Beas, a stellar stream at a heliocentric distance of $\sim$17 \kpc\ that extends $\sim$55 deg across the southern sky, with a proper motion that separates it from both the halo foreground and the known streams in the same region. Beas does not appear in the \texttt{galstreams} compilation \citep{Mateu:2023} or in the \textsc{STREAMFINDER} catalog from \Gaia\ DR3 \citep{Ibata:2024}. Most of its members lie near the main-sequence turnoff at $g \sim 20$--21, where DR3 proper motion uncertainties are several times larger than the intrinsic proper motion spread of the stream, and its sparse giant branch provides few bright stars for searches in \Gaia\ alone.  It is therefore an example of the distant, diffuse streams that \Gaia\ DR4 is well-suited to reveal when combined with deep photometry.

Beas lies close on the sky to several previously known streams (\figref{fig:skymap}), many of which were discovered in DES \citep{Shipp:2018}, and we compare its proper motion with those measured for these streams by \citet{Shipp:2019}. It follows part of the path of the Tucana III stream \citep{Drlica-Wagner:2015}, but Tucana III is farther away ($\sim$25 \kpc) and has a proper motion that differs from that of Beas by $\sim$4 \masyr. The nearby Sutlej stream \citep{Nidever:2024,Burdett:2026} has a proper motion similar to that of Tucana III, and is therefore also kinematically distinct from Beas. Phoenix \citep{Balbinot:2016}, Indus, and Turbio lie at distances similar to that of Beas. One end of Beas approaches Phoenix, whose proper motion differs by $\sim$1.5 \masyr, and Beas crosses Indus, whose proper motion differs by $\sim$4 \masyr\ in declination. Turbio crosses Beas near $\phi_1 \approx -10^\circ$, but its proper motion is not confidently measured. Jhelum passes north of Beas and differs in proper motion by $\sim$5 \masyr. The eastern part of Beas, including the upper branch, overlaps EriPhe \citep{Li:2016}, a diffuse excess of turnoff stars at $\sim$16 \kpc. RR Lyrae in EriPhe span a broad range of proper motions, attributed to Gaia-Enceladus and Helmi streams debris by \citet{Balbinot:2021}, and Beas may account for part of this structure.

In energy and angular momentum, computed for the orbit in the static McMillan17 potential, Beas lies outside the merger groups identified in the local stellar halo \citep{Dodd:2023}, although that sample includes only stars that pass near the Sun. Its angular momentum is close to that of the Helmi streams, but its orbit stays beyond $\sim$14 \kpc. Beas also does not overlap the debris of the Sagittarius dwarf galaxy in the model of \citet{Vasiliev:2021} in either energy or angular momentum. Its closest neighbors in energy and orbital actions are Phoenix and Indus, which have been associated with the LMS-1/Wukong system \citep{Bonaca:2021,Malhan:2022}. Beas lies near the edge of this group, so a common origin is possible, but chemical abundances will be needed to test it.

The nature of the Beas progenitor is not yet clear. Its width of $\sim$230 pc is larger than those of most globular cluster streams and closer to those of streams from dwarf galaxies, and the particle spray models require a total progenitor mass of $\sim$$10^{7}$ \Msun\ (\secref{sec:models}), above the masses of Milky Way globular clusters \citep{Baumgardt:2018}. Cosmological simulations predict that the Milky Way should host more streams from massive dwarf galaxies than are currently known \citep{Shipp:2023}, and that tidal disruption is common among Milky Way satellites \citep{Shipp:2025,Riley:2025,Riley:2026}. If Beas formed from a dwarf galaxy, it may be one of these missing streams. Its metallicity of [Fe/H] $\approx -1.6$ is also consistent with that of Milky Way satellites. Confirming the nature of the progenitor will require spectroscopy. Its candidate members brighter than $g \sim 20$ are within reach of current multi-object spectrographs. A spread in metallicity among these stars would indicate a dwarf galaxy origin, and their radial velocities will further constrain the orbit of the stream and the mass of its progenitor.

Beas lies within the DES footprint, one of the most thoroughly searched regions of the sky, where it was not identified as a stream by previous photometric or proper motion searches. Its discovery highlights how much of the Milky Way's stream population may remain undetected, even in well-studied regions, particularly for wide, diffuse streams that are difficult to identify in individual datasets. A more complete census is needed to reconstruct the Milky Way's accretion history and satellite disruption, test predictions from cosmological simulations, and use streams to probe the Milky Way's dark matter halo and its interaction with the LMC. We expect \Gaia\ DR4 to contain many more streams like Beas, which can be found by pairing its proper motions with deep photometry from DELVE and other wide-field surveys. In the coming years, Rubin LSST \citep{Ivezic:2019}, Euclid \citep{EuclidCollaboration:2025}, and Roman \citep{Spergel:2015} will push these searches deeper, with LSST and Roman also measuring proper motions well beyond the \Gaia\ limit, bringing us closer to a complete census of tidal debris in the Milky Way halo.

\begin{acknowledgments}
The authors acknowledge support from the DiRAC Institute in the Department of Astronomy at the University of Washington. The DiRAC Institute is supported through generous gifts from the Charles and Lisa Simonyi Fund for Arts and Sciences, Janet and Lloyd Frink, and the Washington Research Foundation.
AA acknowledges support from the Gordon and Betty Moore Foundation. This material is based upon work supported by the National Science Foundation under Grant No. 2607217.

The DELVE project is partially supported by the NASA Fermi Guest Investigator Program Cycle 9 No.\ 91201 and by Fermilab LDRD project L2019-011. This material is based upon work supported by the National Science Foundation under Grant No.\ AST-2108168, AST-2108169, AST-2307126, and AST-2407526. This research award is partially funded by a generous gift of Charles Simonyi to the NSF Division of Astronomical Sciences. The award is made in recognition of significant contributions to Rubin Observatory's Legacy Survey of Space and Time. Any opinions, findings, and conclusions or recommendations expressed in this material are those of the author(s) and do not necessarily reflect the views of the National Science Foundation.

This project used data obtained with the Dark Energy Camera (DECam), which was constructed by the Dark Energy Survey (DES) collaboration. Funding for the DES Projects has been provided by the U.S. Department of Energy, the U.S. National Science Foundation, the Ministry of Science and Education of Spain, the Science and Technology Facilities Council of the United Kingdom, the Higher Education Funding Council for England, the National Center for Supercomputing Applications at the University of Illinois at Urbana-Champaign, the Kavli Institute of Cosmological Physics at the University of Chicago, the Center for Cosmology and Astro-Particle Physics at the Ohio State University, the Mitchell Institute for Fundamental Physics and Astronomy at Texas A\&M University, Financiadora de Estudos e Projetos, Funda\c{c}\~{a}o Carlos Chagas Filho de Amparo \`{a} Pesquisa do Estado do Rio de Janeiro, Conselho Nacional de Desenvolvimento Cient\'{\i}fico e Tecnol\'{o}gico and the Minist\'{e}rio da Ci\^{e}ncia, Tecnologia e Inova\c{c}\~{a}o, the Deutsche Forschungsgemeinschaft and the Collaborating Institutions in the Dark Energy Survey.

The Collaborating Institutions are Argonne National Laboratory, the University of California at Santa Cruz, the University of Cambridge, Centro de Investigaciones Energ\'{e}ticas, Medioambientales y Tecnol\'{o}gicas-Madrid, the University of Chicago, University College London, the DES-Brazil Consortium, the University of Edinburgh, the Eidgen\"{o}ssische Technische Hochschule (ETH) Z\"{u}rich, Fermi National Accelerator Laboratory, the University of Illinois at Urbana-Champaign, the Institut de Ci\`{e}ncies de l'Espai (IEEC/CSIC), the Institut de F\'{\i}sica d'Altes Energies, Lawrence Berkeley National Laboratory, the Ludwig-Maximilians Universit\"{a}t M\"{u}nchen and the associated Excellence Cluster Universe, the University of Michigan, NSF NOIRLab, the University of Nottingham, The Ohio State University, the University of Pennsylvania, the University of Portsmouth, SLAC National Accelerator Laboratory, Stanford University, the University of Sussex, Texas A\&M University, and the OzDES Membership Consortium.

Based in part on observations at NSF Cerro Tololo Inter-American Observatory at NSF NOIRLab (NOIRLab Prop.\ ID 2012B-0001, PI: J.~Frieman; NOIRLab Prop.\ ID 2019A-0305, PI: A.~Drlica-Wagner), which is managed by the Association of Universities for Research in Astronomy (AURA) under a cooperative agreement with the National Science Foundation.

The DES data management system is supported by the National Science Foundation under Grant Numbers AST-1138766 and AST-1536171. The DES participants from Spanish institutions are partially supported by MICINN under grants PID2021-123012, PID2021-128989, PID2022-141079, SEV-2016-0588, CEX2020-001058-M and CEX2020-001007-S, some of which include ERDF funds from the European Union. IFAE is partially funded by the CERCA program of the Generalitat de Catalunya. We acknowledge support from the Brazilian Instituto Nacional de Ci\^{e}ncia e Tecnologia (INCT) do e-Universo (CNPq grant 465376/2014-2).

This work has made use of data from the European Space Agency (ESA) mission {\it Gaia} (\url{https://www.cosmos.esa.int/gaia}), processed by the {\it Gaia} Data Processing and Analysis Consortium (DPAC, \url{https://www.cosmos.esa.int/web/gaia/dpac/consortium}). Funding for the DPAC has been provided by national institutions, in particular the institutions participating in the {\it Gaia} Multilateral Agreement.

Portions of the text of this manuscript were drafted and edited with the assistance of the Claude large language model (Anthropic), which was also used to help write and debug analysis and plotting code. The authors reviewed all text and code and are responsible for the content and conclusions of this work.
\end{acknowledgments}

\begin{contribution}
NS discovered the stream, carried out its initial characterization, and led the writing of the manuscript. PSF and ESB characterized the stream and identified its members. AA fit the orbit and ran the particle spray models. All authors contributed to the writing.
\end{contribution}

\facilities{Blanco (DECam), Gaia}

\software{Agama \citep{Vasiliev:2019}, Astropy \citep{Astropy:2013,Astropy:2018,Astropy:2022}, emcee \citep{Foreman-Mackey:2013}, gala \citep{Price-Whelan:2017}, HEALPix/healpy \citep{Gorski:2005,Zonca:2019}, HATS and LSDB \citep{Caplar:2025}, Matplotlib \citep{Hunter:2007}, nbody\_streams \citep{Arora:2026}, NumPy \citep{Harris:2020}, ugali \citep{Bechtol:2015}}

\bibliography{refs}{}

\begin{thebibliography}{}
\expandafter\ifx\csname natexlab\endcsname\relax\def\natexlab#1{#1}\fi
\providecommand{\url}[1]{\href{#1}{#1}}
\providecommand{\dodoi}[1]{doi:~\href{http://doi.org/#1}{\nolinkurl{#1}}}
\providecommand{\doeprint}[1]{\href{http://ascl.net/#1}{\nolinkurl{http://ascl.net/#1}}}
\providecommand{\doarXiv}[1]{\href{https://arxiv.org/abs/#1}{\nolinkurl{https://arxiv.org/abs/#1}}}

\bibitem[{A. {Arora} {et~al.}(2026){Arora}, {Ferguson}, {Nibauer}, {Shipp}, {Reddy}, {Vasiliev}, {Kohm}, {Marin}, {Price-Whelan}, {Erkal}, {Pearson}, {Wetzel}, {Bailin}, \& {Feldmann}}]{Arora:2026}
{Arora}, A., {Ferguson}, P.~S., {Nibauer}, J., {et~al.} 2026, \bibinfo{title}{{No Stream Left Unscathed: The Imprint of a Host Galaxy},} \apj, 1008, 91, \dodoi{10.3847/1538-4357/ae89af}

\bibitem[{ {Astropy Collaboration} {et~al.}(2022){Astropy Collaboration}, {Price-Whelan}, {Lim}, {Earl}, {Starkman}, {Bradley}, {Shupe}, {et~al.}}]{Astropy:2022}
{Astropy Collaboration}, {Price-Whelan}, A.~M., {Lim}, P.~L., {et~al.} 2022, \bibinfo{title}{The Astropy Project: Sustaining and Growing a Community-oriented Open-source Project and the Latest Major Release (v5.0) of the Core Package,} \apj, 935, 167, \dodoi{10.3847/1538-4357/ac7c74}

\bibitem[{ {Astropy Collaboration} {et~al.}(2018){Astropy Collaboration}, {Price-Whelan}, {Sip{\H{o}}cz}, {G{\"u}nther}, {Lim}, {et~al.}}]{Astropy:2018}
{Astropy Collaboration}, {Price-Whelan}, A.~M., {Sip{\H{o}}cz}, B.~M., {et~al.} 2018, \bibinfo{title}{The Astropy Project: Building an Open-science Project and Status of the v2.0 Core Package,} \aj, 156, 123, \dodoi{10.3847/1538-3881/aabc4f}

\bibitem[{ {Astropy Collaboration} {et~al.}(2013){Astropy Collaboration}, {Robitaille}, {Tollerud}, {Greenfield}, {Droettboom}, {et~al.}}]{Astropy:2013}
{Astropy Collaboration}, {Robitaille}, T.~P., {Tollerud}, E.~J., {et~al.} 2013, \bibinfo{title}{Astropy: A community Python package for astronomy,} \aap, 558, A33, \dodoi{10.1051/0004-6361/201322068}

\bibitem[{E. {Balbinot} \& A. {Helmi}(2021){Balbinot} \& {Helmi}}]{Balbinot:2021}
{Balbinot}, E., \& {Helmi}, A. 2021, \bibinfo{title}{{Linking nearby stellar streams to more distant halo overdensities},} \aap, 654, A15, \dodoi{10.1051/0004-6361/202141015}

\bibitem[{E. {Balbinot} {et~al.}(2016){Balbinot}, {Yanny}, {Li}, {Santiago}, {Marshall}, {Finley}, {Pieres}, {Abbott}, {Abdalla}, {Allam}, {Benoit-L{\'e}vy}, {Bernstein}, {Bertin}, {Brooks}, {Burke}, {Carnero Rosell}, {Carrasco Kind}, {Carretero}, {Cunha}, {da Costa}, {DePoy}, {Desai}, {Diehl}, {Doel}, {Estrada}, {Flaugher}, {Frieman}, {Gerdes}, {Gruen}, {Gruendl}, {Honscheid}, {James}, {Kuehn}, {Kuropatkin}, {Lahav}, {March}, {Martini}, {Miquel}, {Nichol}, {Ogando}, {Romer}, {Sanchez}, {Schubnell}, {Sevilla-Noarbe}, {Smith}, {Soares-Santos}, {Sobreira}, {Suchyta}, {Tarle}, {Thomas}, {Tucker}, {Walker}, \& {DES Collaboration}}]{Balbinot:2016}
{Balbinot}, E., {Yanny}, B., {Li}, T.~S., {et~al.} 2016, \bibinfo{title}{{The Phoenix Stream: A Cold Stream in the Southern Hemisphere},} \apj, 820, 58, \dodoi{10.3847/0004-637X/820/1/58}

\bibitem[{H. {Baumgardt} \& M. {Hilker}(2018){Baumgardt} \& {Hilker}}]{Baumgardt:2018}
{Baumgardt}, H., \& {Hilker}, M. 2018, \bibinfo{title}{{A catalogue of masses, structural parameters, and velocity dispersion profiles of 112 Milky Way globular clusters},} \mnras, 478, 1520, \dodoi{10.1093/mnras/sty1057}

\bibitem[{K. {Bechtol} {et~al.}(2015){Bechtol}, {Drlica-Wagner}, {Balbinot}, {Pieres}, {Simon}, {et~al.}}]{Bechtol:2015}
{Bechtol}, K., {Drlica-Wagner}, A., {Balbinot}, E., {et~al.} 2015, \bibinfo{title}{Eight New Milky Way Companions Discovered in First-year Dark Energy Survey Data,} \apj, 807, 50, \dodoi{10.1088/0004-637X/807/1/50}

\bibitem[{K. {Bechtol} {et~al.}(2025){Bechtol}, {Sevilla-Noarbe}, {Drlica-Wagner}, {et~al.}}]{Bechtol:2025}
{Bechtol}, K., {Sevilla-Noarbe}, I., {Drlica-Wagner}, A., {et~al.} 2025, \bibinfo{title}{Dark Energy Survey Year 6 Results: Photometric Data Set for Cosmology,} arXiv e-prints, \dodoi{10.48550/arXiv.2501.05739}

\bibitem[{E.~F. {Bell} {et~al.}(2008){Bell}, {Zucker}, {Belokurov}, {Sharma}, {Johnston}, {Bullock}, {Hogg}, {Jahnke}, {de Jong}, {Beers}, {Evans}, {Grebel}, {Ivezi{\'c}}, {Koposov}, {Rix}, {Schneider}, {Steinmetz}, \& {Zolotov}}]{Bell:2008}
{Bell}, E.~F., {Zucker}, D.~B., {Belokurov}, V., {et~al.} 2008, \bibinfo{title}{{The Accretion Origin of the Milky Way's Stellar Halo},} \apj, 680, 295, \dodoi{10.1086/588032}

\bibitem[{V. {Belokurov} {et~al.}(2006){Belokurov}, {Zucker}, {Evans}, {et~al.}}]{Belokurov:2006}
{Belokurov}, V., {Zucker}, D.~B., {Evans}, N.~W., {et~al.} 2006, \bibinfo{title}{The Field of Streams: Sagittarius and Its Siblings,} \apjl, 642, L137, \dodoi{10.1086/504797}

\bibitem[{M. {Bennett} \& J. {Bovy}(2019){Bennett} \& {Bovy}}]{Bennett:2019}
{Bennett}, M., \& {Bovy}, J. 2019, \bibinfo{title}{{Vertical waves in the solar neighbourhood in Gaia DR2},} \mnras, 482, 1417, \dodoi{10.1093/mnras/sty2813}

\bibitem[{E.~J. {Bernard} {et~al.}(2016){Bernard}, {Ferguson}, {Schlafly}, {et~al.}}]{Bernard:2016}
{Bernard}, E.~J., {Ferguson}, A.~M.~N., {Schlafly}, E.~F., {et~al.} 2016, \bibinfo{title}{A synoptic map of halo substructures from the Pan-STARRS1 3$\pi$ survey,} \mnras, 463, 1759, \dodoi{10.1093/mnras/stw2134}

\bibitem[{A. {Bonaca} {et~al.}(2019){Bonaca}, {Hogg}, {Price-Whelan}, \& {Conroy}}]{Bonaca:2019}
{Bonaca}, A., {Hogg}, D.~W., {Price-Whelan}, A.~M., \& {Conroy}, C. 2019, \bibinfo{title}{The Spur and the Gap in GD-1: Dynamical Evidence for a Dark Substructure in the Milky Way Halo,} \apj, 880, 38, \dodoi{10.3847/1538-4357/ab2873}

\bibitem[{A. {Bonaca} \& A.~M. {Price-Whelan}(2025){Bonaca} \& {Price-Whelan}}]{Bonaca:2025}
{Bonaca}, A., \& {Price-Whelan}, A.~M. 2025, \bibinfo{title}{Stellar streams in the Gaia era,} New Astronomy Reviews, 100, 101713.
\newblock \doarXiv{2405.19410}

\bibitem[{A. {Bonaca} {et~al.}(2021){Bonaca}, {Naidu}, {Conroy}, {Caldwell}, {Cargile}, {Han}, {Johnson}, {Kruijssen}, {Myeong}, {Speagle}, {Ting}, \& {Zaritsky}}]{Bonaca:2021}
{Bonaca}, A., {Naidu}, R.~P., {Conroy}, C., {et~al.} 2021, \bibinfo{title}{{Orbital Clustering Identifies the Origins of Galactic Stellar Streams},} \apjl, 909, L26.
\newblock \doarXiv{2012.09171}

\bibitem[{J. {Bovy} {et~al.}(2016){Bovy}, {Bahmanyar}, {Fritz}, \& {Kallivayalil}}]{Bovy:2016}
{Bovy}, J., {Bahmanyar}, A., {Fritz}, T.~K., \& {Kallivayalil}, N. 2016, \bibinfo{title}{The Shape of the Inner Milky Way Halo from Observations of the Pal 5 and GD-1 Stellar Streams,} \apj, 833, 31, \dodoi{10.3847/1538-4357/833/1/31}

\bibitem[{J.~S. {Bullock} \& K.~V. {Johnston}(2005){Bullock} \& {Johnston}}]{Bullock:2005}
{Bullock}, J.~S., \& {Johnston}, K.~V. 2005, \bibinfo{title}{{Tracing Galaxy Formation with Stellar Halos. I. Methods},} \apj, 635, 931, \dodoi{10.1086/497422}

\bibitem[{E.~S. {Burdett} {et~al.}(2026){Burdett}, {Shipp}, {Ferguson}, {Arora}, {Khullar}, {Tan}, {Carlin}, {Cerny}, {Crnojevi{\'c}}, {Drlica-Wagner}, {Erkal}, {Ji}, {Limberg}, {Massana}, {No{\"e}l}, {Pace}, {Riley}, {Sand}, {Stringfellow}, {Carballo-Bello}, {Chiti}, {Choi}, {James}, {Mart{\'\i}nez-V{\'a}zquez}, {Medina}, {Mutlu-Pakdil}, {Navabi}, {Nidever}, {Vivas}, \& {Zenteno}}]{Burdett:2026}
{Burdett}, E.~S., {Shipp}, N., {Ferguson}, P.~S., {et~al.} 2026, \bibinfo{title}{{A Tributary of Tucana III? The Sutlej Stellar Stream in DELVE DR3},} arXiv e-prints, arXiv:2611.29794, \dodoi{10.48550/arXiv.2611.29794}

\bibitem[{A. {Bystr{\"o}m} {et~al.}(2025){Bystr{\"o}m}, {Koposov}, {Lilleengen}, {Li}, {Bell}, {Beraldo e Silva}, {Carrillo}, {Chandra}, {Gnedin}, {Han}, {Medina}, {Najita}, {Riley}, {Thomas}, {Valluri}, {Aguilar}, {Ahlen}, {Allende Prieto}, {Brooks}, {Claybaugh}, {Cole}, {Dawson}, {de la Macorra}, {Font-Ribera}, {Forero-Romero}, {Gazta{\~n}aga}, {Gontcho}, {Kremin}, {Lambert}, {Landriau}, {Le Guillou}, {Levi}, {Meisner}, {Miquel}, {Moustakas}, {Prada}, {P{\'e}rez-R{\`a}fols}, {Rossi}, {Sanchez}, {Schlegel}, {Schubnell}, {Sprayberry}, {Tarl{\'e}}, {Weaver}, \& {Zou}}]{Bystrom:2025}
{Bystr{\"o}m}, A., {Koposov}, S.~E., {Lilleengen}, S., {et~al.} 2025, \bibinfo{title}{{Exploring the interaction between the MW and LMC with a large sample of blue horizontal branch stars from the DESI survey},} \mnras, 542, 560, \dodoi{10.1093/mnras/staf1219}

\bibitem[{N. {Caplar} {et~al.}(2025){Caplar}, {Beebe}, {Branton}, {Campos}, {Connolly}, {DeLucchi}, {Jones}, {Juric}, {Kubica}, {Malanchev}, {Mandelbaum}, \& {McGuire}}]{Caplar:2025}
{Caplar}, N., {Beebe}, W., {Branton}, D., {et~al.} 2025, \bibinfo{title}{{Using LSDB to enable large-scale catalog distribution, cross-matching, and analytics},} arXiv e-prints, arXiv:2501.02103, \dodoi{10.48550/arXiv.2501.02103}

\bibitem[{W. {Cerny} {et~al.}(2023){Cerny} {et~al.}}]{Cerny:2023}
{Cerny}, W., {et~al.} 2023, \bibinfo{title}{Six More Ultra-faint Milky Way Companions Discovered in the DECam Local Volume Exploration Survey,} \apj, 953, 1, \dodoi{10.3847/1538-4357/acdd78}

\bibitem[{G. {Chabrier}(2003){Chabrier}}]{Chabrier:2003}
{Chabrier}, G. 2003, \bibinfo{title}{Galactic Stellar and Substellar Initial Mass Function,} \pasp, 115, 763, \dodoi{10.1086/376392}

\bibitem[{K.~C. {Chambers} {et~al.}(2016){Chambers}, {Magnier}, {Metcalfe}, {et~al.}}]{Chambers:2016}
{Chambers}, K.~C., {Magnier}, E.~A., {Metcalfe}, N., {et~al.} 2016, \bibinfo{title}{The Pan-STARRS1 Surveys,} arXiv e-prints, \dodoi{10.48550/arXiv.1612.05560}

\bibitem[{Y. {Chen} {et~al.}(2025){Chen}, {Valluri}, {Gnedin}, \& {Ash}}]{Chen:2025}
{Chen}, Y., {Valluri}, M., {Gnedin}, O.~Y., \& {Ash}, N. 2025, \bibinfo{title}{{Improved Particle Spray Algorithm for Modeling Globular Cluster Streams},} \apjs, 276, 32, \dodoi{10.3847/1538-4365/ad9904}

\bibitem[{J. {Choi} {et~al.}(2016){Choi}, {Dotter}, {Conroy}, {Cantiello}, {Paxton}, \& {Johnson}}]{Choi:2016}
{Choi}, J., {Dotter}, A., {Conroy}, C., {et~al.} 2016, \bibinfo{title}{{Mesa Isochrones and Stellar Tracks (MIST). I. Solar-scaled Models},} \apj, 823, 102, \dodoi{10.3847/0004-637X/823/2/102}

\bibitem[{G. {Clementini} {et~al.}(2023){Clementini} {et~al.}}]{Clementini:2023}
{Clementini}, G., {et~al.} 2023, \bibinfo{title}{Gaia Data Release 3. Specific processing and validation of all-sky RR Lyrae and Cepheid stars: The RR Lyrae sample,} \aap, 674, A18, \dodoi{10.1051/0004-6361/202243964}

\bibitem[{ {Dark Energy Survey Collaboration} {et~al.}(2016){Dark Energy Survey Collaboration}, {Abbott}, {Abdalla}, {et~al.}}]{DES:2016}
{Dark Energy Survey Collaboration}, {Abbott}, T., {Abdalla}, F.~B., {et~al.} 2016, \bibinfo{title}{The Dark Energy Survey: more than dark energy -- an overview,} \mnras, 460, 1270, \dodoi{10.1093/mnras/stw641}

\bibitem[{E. {Dodd} {et~al.}(2023){Dodd}, {Callingham}, {Helmi}, {Matsuno}, {Ruiz-Lara}, {Balbinot}, \& {L{\"o}vdal}}]{Dodd:2023}
{Dodd}, E., {Callingham}, T.~M., {Helmi}, A., {et~al.} 2023, \bibinfo{title}{{Gaia DR3 view of dynamical substructure in the stellar halo near the Sun},} \aap, 670, L2.
\newblock \doarXiv{2206.11248}

\bibitem[{A. {Dotter}(2016){Dotter}}]{Dotter:2016}
{Dotter}, A. 2016, \bibinfo{title}{{MESA Isochrones and Stellar Tracks (MIST) 0: Methods for the Construction of Stellar Isochrones},} \apjs, 222, 8, \dodoi{10.3847/0067-0049/222/1/8}

\bibitem[{R. {Drimmel} \& E. {Poggio}(2018){Drimmel} \& {Poggio}}]{Drimmel:2018}
{Drimmel}, R., \& {Poggio}, E. 2018, \bibinfo{title}{{On the Solar Velocity},} Research Notes of the American Astronomical Society, 2, 210, \dodoi{10.3847/2515-5172/aaef8b}

\bibitem[{A. {Drlica-Wagner} {et~al.}(2015){Drlica-Wagner}, {Bechtol}, {Rykoff}, {et~al.}}]{Drlica-Wagner:2015}
{Drlica-Wagner}, A., {Bechtol}, K., {Rykoff}, E.~S., {et~al.} 2015, \bibinfo{title}{Eight Ultra-faint Galaxy Candidates Discovered in Year Two of the Dark Energy Survey,} \apj, 813, 109, \dodoi{10.1088/0004-637X/813/2/109}

\bibitem[{A. {Drlica-Wagner} {et~al.}(2021){Drlica-Wagner}, {Carlin}, {Nidever}, {et~al.}}]{Drlica-Wagner:2021}
{Drlica-Wagner}, A., {Carlin}, J.~L., {Nidever}, D.~L., {et~al.} 2021, \bibinfo{title}{The DECam Local Volume Exploration Survey: Overview and First Data Release,} \apjs, 256, 2, \dodoi{10.3847/1538-4365/ac079d}

\bibitem[{D. {Erkal} {et~al.}(2016){Erkal}, {Belokurov}, {Bovy}, \& {Sanders}}]{Erkal:2016}
{Erkal}, D., {Belokurov}, V., {Bovy}, J., \& {Sanders}, J.~L. 2016, \bibinfo{title}{The number and size of subhalo-induced gaps in stellar streams,} \mnras, 463, 102, \dodoi{10.1093/mnras/stw1957}

\bibitem[{D. {Erkal} {et~al.}(2019){Erkal}, {Belokurov}, {Laporte}, {et~al.}}]{Erkal:2019}
{Erkal}, D., {Belokurov}, V., {Laporte}, C.~F.~P., {et~al.} 2019, \bibinfo{title}{The total mass of the Large Magellanic Cloud from its perturbation on the Orphan stream,} \mnras, 487, 2685, \dodoi{10.1093/mnras/stz1371}

\bibitem[{ {Euclid Collaboration} {et~al.}(2025){Euclid Collaboration}, {Mellier}, {Abdurro'uf}, {Acevedo Barroso}, {Ach{\'u}carro}, {Adamek}, {Adam}, {Addison}, {Aghanim}, {Aguena}, {Ajani}, {Akrami}, {Al-Bahlawan}, {Alavi}, {Albuquerque}, {Alestas}, {Alguero}, {Allaoui}, {Allen}, {Allevato}, {Alonso-Tetilla}, {Altieri}, {Alvarez-Candal}, {Alvi}, {Amara}, {Amendola}, {Amiaux}, {Andika}, {Andreon}, {Andrews}, {Angora}, {Angulo}, {Annibali}, {Anselmi}, {Anselmi}, {Arcari}, {Archidiacono}, {Aric{\`o}}, {Arnaud}, {Arnouts}, {Asgari}, {Asorey}, {Atayde}, {Atek}, {Atrio-Barandela}, {Aubert}, {Aubourg}, {Auphan}, {Auricchio}, {Aussel}, {Aussel}, {Avelino}, {Avgoustidis}, {Avila}, {Awan}, {Azzollini}, {Baccigalupi}, {Bachelet}, {Bacon}, {Baes}, {Bagley}, {Bahr-Kalus}, {Balaguera-Antolinez}, {Balbinot}, {Balcells}, {Baldi}, {Baldry}, {Balestra}, {Ballardini}, {Ballester}, {Balogh}, {Ba{\~n}ados}, {Barbier}, {Bardelli}, {Baron}, {Barreiro}, {Barrena}, {Barriere}, {Barros}, {Barthelemy}, {Bartolo}, {Basset},
  {Battaglia}, {Battisti}, {Baugh}, {Baumont}, {Bazzanini}, {Beaulieu}, {Beckmann}, {Belikov}, {Bel}, {Bellagamba}, {Bella}, {Bellini}, {Benabed}, {Bender}, {Benevento}, {Bennett}, {Benson}, {Bergamini}, {Bermejo-Climent}, {Bernardeau}, {Bertacca}, {Berthe}, {Berthier}, {Bethermin}, {Beutler}, {Bevillon}, {Bhargava}, {Bhatawdekar}, {Bianchi}, {Bisigello}, {Biviano}, {Blake}, {Blanchard}, {Blazek}, {Blot}, {Bosco}, {Bodendorf}, {Boenke}, {B{\"o}hringer}, {Boldrini}, {Bolzonella}, {Bonchi}, {Bonici}, {Bonino}, {Bonino}, {Bonvin}, {Bon}, {Booth}, {Borgani}, {Borlaff}, {Borsato}, {Bose}, {Botticella}, {Boucaud}, {Bouche}, {Boucher}, {Boutigny}, {Bouvard}, {Bouwens}, {Bouy}, {Bowler}, {Bozza}, {Bozzo}, {Branchini}, {Brando}, {Brau-Nogue}, {Brekke}, {Bremer}, {Brescia}, {Breton}, {Brinchmann}, {Brinckmann}, {Brockley-Blatt}, {Brodwin}, {Brouard}, {Brown}, {Bruton}, {Bucko}, {Buddelmeijer}, {Buenadicha}, {Buitrago}, {Burger}, {Burigana}, {Busillo}, {Busonero}, {Cabanac}, {Cabayol-Garcia}, {Cagliari}, {Caillat},
  {Caillat}, {Calabrese}, {Calabro}, {Calderone}, {Calura}, {Camacho Quevedo}, {Camera}, {Campos}, {Ca{\~n}as-Herrera}, {Candini}, {Cantiello}, {Capobianco}, {Cappellaro}, {Cappelluti}, {Cappi}, {Caputi}, {Cara}, {Carbone}, {Cardone}, {Carella}, {Carlberg}, {Carle}, {Carminati}, {Caro}, {Carrasco}, {Carretero}, {Carrilho}, {Carron Duque}, \& {Carry}}]{EuclidCollaboration:2025}
{Euclid Collaboration}, {Mellier}, Y., {Abdurro'uf}, {et~al.} 2025, \bibinfo{title}{{Euclid: I. Overview of the Euclid mission},} \aap, 697, A1, \dodoi{10.1051/0004-6361/202450810}

\bibitem[{B. {Flaugher} {et~al.}(2015){Flaugher}, {Diehl}, {Honscheid}, {et~al.}}]{Flaugher:2015}
{Flaugher}, B., {Diehl}, H.~T., {Honscheid}, K., {et~al.} 2015, \bibinfo{title}{The Dark Energy Camera,} \aj, 150, 150, \dodoi{10.1088/0004-6256/150/5/150}

\bibitem[{D. {Foreman-Mackey} {et~al.}(2013){Foreman-Mackey}, {Hogg}, {Lang}, \& {Goodman}}]{Foreman-Mackey:2013}
{Foreman-Mackey}, D., {Hogg}, D.~W., {Lang}, D., \& {Goodman}, J. 2013, \bibinfo{title}{{emcee: The MCMC Hammer},} \pasp, 125, 306, \dodoi{10.1086/670067}

\bibitem[{ {Gaia Collaboration} {et~al.}(2026){Gaia Collaboration}, {Brown}, {Vallenari}, {Sahlmann}, {de Bruijne}, {Prusti}, {et~al.}}]{Gaia:2026}
{Gaia Collaboration}, {Brown}, A.~G.~A., {Vallenari}, A., {et~al.} 2026, \bibinfo{title}{{Gaia Data Release 4: Content and properties},} \aap, submitted

\bibitem[{ {Gaia Collaboration} {et~al.}(2018){Gaia Collaboration}, {Brown}, {Vallenari}, {et~al.}}]{Gaia:2018}
{Gaia Collaboration}, {Brown}, A.~G.~A., {Vallenari}, A., {et~al.} 2018, \bibinfo{title}{Gaia Data Release 2. Summary of the contents and survey properties,} \aap, 616, A1, \dodoi{10.1051/0004-6361/201833051}

\bibitem[{ {Gaia Collaboration} {et~al.}(2023){Gaia Collaboration}, {Vallenari}, {Brown}, {et~al.}}]{Gaia:2023}
{Gaia Collaboration}, {Vallenari}, A., {Brown}, A.~G.~A., {et~al.} 2023, \bibinfo{title}{Gaia Data Release 3. Summary of the content and survey properties,} \aap, 674, A1, \dodoi{10.1051/0004-6361/202243940}

\bibitem[{ {Gaia Collaboration} {et~al.}(2016){Gaia Collaboration}, {Prusti}, {de Bruijne}, {Brown}, {Vallenari}, {Babusiaux}, {Bailer-Jones}, {Bastian}, {Biermann}, {Evans}, {Eyer}, {Jansen}, {Jordi}, {Klioner}, {Lammers}, {Lindegren}, {Luri}, {Mignard}, {Milligan}, {Panem}, {Poinsignon}, {Pourbaix}, {Randich}, {Sarri}, {Sartoretti}, {Siddiqui}, {Soubiran}, {Valette}, {van Leeuwen}, {Walton}, {Aerts}, {Arenou}, {Cropper}, {Drimmel}, {H{\o}g}, {Katz}, {Lattanzi}, {O'Mullane}, {Grebel}, {Holland}, {Huc}, {Passot}, {Bramante}, {Cacciari}, {Casta{\~n}eda}, {Chaoul}, {Cheek}, {De Angeli}, {Fabricius}, {Guerra}, {Hern{\'a}ndez}, {Jean-Antoine-Piccolo}, {Masana}, {Messineo}, {Mowlavi}, {Nienartowicz}, {Ord{\'o}{\~n}ez-Blanco}, {Panuzzo}, {Portell}, {Richards}, {Riello}, {Seabroke}, {Tanga}, {Th{\'e}venin}, {Torra}, {Els}, {Gracia-Abril}, {Comoretto}, {Garcia-Reinaldos}, {Lock}, {Mercier}, {Altmann}, {Andrae}, {Astraatmadja}, {Bellas-Velidis}, {Benson}, {Berthier}, {Blomme}, {Busso}, {Carry}, {Cellino},
  {Clementini}, {Cowell}, {Creevey}, {Cuypers}, {Davidson}, {De Ridder}, {de Torres}, {Delchambre}, {Dell'Oro}, {Ducourant}, {Fr{\'e}mat}, {Garc{\'\i}a-Torres}, {Gosset}, {Halbwachs}, {Hambly}, {Harrison}, {Hauser}, {Hestroffer}, {Hodgkin}, {Huckle}, {Hutton}, {Jasniewicz}, {Jordan}, {Kontizas}, {Korn}, {Lanzafame}, {Manteiga}, {Moitinho}, {Muinonen}, {Osinde}, {Pancino}, {Pauwels}, {Petit}, {Recio-Blanco}, {Robin}, {Sarro}, {Siopis}, {Smith}, {Smith}, {Sozzetti}, {Thuillot}, {van Reeven}, {Viala}, {Abbas}, {Abreu Aramburu}, {Accart}, {Aguado}, {Allan}, {Allasia}, {Altavilla}, {{\'A}lvarez}, {Alves}, {Anderson}, {Andrei}, {Anglada Varela}, {Antiche}, {Antoja}, {Ant{\'o}n}, {Arcay}, {Atzei}, {Ayache}, {Bach}, {Baker}, {Balaguer-N{\'u}{\~n}ez}, {Barache}, {Barata}, {Barbier}, {Barblan}, {Baroni}, {Barrado y Navascu{\'e}s}, {Barros}, {Barstow}, {Becciani}, {Bellazzini}, {Bellei}, {Bello Garc{\'\i}a}, {Belokurov}, {Bendjoya}, {Berihuete}, {Bianchi}, {Bienaym{\'e}}, {Billebaud}, {Blagorodnova}, {Blanco-Cuaresma},
  {Boch}, {Bombrun}, {Borrachero}, {Bouquillon}, {Bourda}, {Bouy}, {Bragaglia}, {Breddels}, {Brouillet}, {Br{\"u}semeister}, {Bucciarelli}, {Budnik}, {Burgess}, {Burgon}, {Burlacu}, {Busonero}, {Buzzi}, {Caffau}, {Cambras}, {Campbell}, {Cancelliere}, {Cantat-Gaudin}, {Carlucci}, {Carrasco}, {Castellani}, {Charlot}, {Charnas}, {Charvet}, {Chassat}, {Chiavassa}, {Clotet}, {Cocozza}, {Collins}, {Collins}, \& {Costigan}}]{Gaia:2016}
{Gaia Collaboration}, {Prusti}, T., {de Bruijne}, J.~H.~J., {et~al.} 2016, \bibinfo{title}{{The Gaia mission},} \aap, 595, A1, \dodoi{10.1051/0004-6361/201629272}

\bibitem[{K.~M. {G{\'o}rski} {et~al.}(2005){G{\'o}rski}, {Hivon}, {Banday}, {Wandelt}, {Hansen}, {Reinecke}, \& {Bartelmann}}]{Gorski:2005}
{G{\'o}rski}, K.~M., {Hivon}, E., {Banday}, A.~J., {et~al.} 2005, \bibinfo{title}{HEALPix: A Framework for High-Resolution Discretization and Fast Analysis of Data Distributed on the Sphere,} \apj, 622, 759, \dodoi{10.1086/427976}

\bibitem[{ {GRAVITY Collaboration} {et~al.}(2018){GRAVITY Collaboration}, {Abuter}, {Amorim}, {Anugu}, {Baub{\"o}ck}, {Benisty}, {Berger}, {Blind}, {Bonnet}, {Brandner}, {Buron}, {Collin}, {Chapron}, {Cl{\'e}net}, {Coud{\'e} Du Foresto}, {de Zeeuw}, {Deen}, {Delplancke-Str{\"o}bele}, {Dembet}, {Dexter}, {Duvert}, {Eckart}, {Eisenhauer}, {Finger}, {F{\"o}rster Schreiber}, {F{\'e}dou}, {Garcia}, {Garcia Lopez}, {Gao}, {Gendron}, {Genzel}, {Gillessen}, {Gordo}, {Habibi}, {Haubois}, {Haug}, {Hau{\ss}mann}, {Henning}, {Hippler}, {Horrobin}, {Hubert}, {Hubin}, {Jimenez Rosales}, {Jochum}, {Jocou}, {Kaufer}, {Kellner}, {Kendrew}, {Kervella}, {Kok}, {Kulas}, {Lacour}, {Lapeyr{\`e}re}, {Lazareff}, {Le Bouquin}, {L{\'e}na}, {Lippa}, {Lenzen}, {M{\'e}rand}, {M{\"u}ler}, {Neumann}, {Ott}, {Palanca}, {Paumard}, {Pasquini}, {Perraut}, {Perrin}, {Pfuhl}, {Plewa}, {Rabien}, {Ram{\'\i}rez}, {Ramos}, {Rau}, {Rodr{\'\i}guez-Coira}, {Rohloff}, {Rousset}, {Sanchez-Bermudez}, {Scheithauer}, {Sch{\"o}ller}, {Schuler}, {Spyromilio},
  {Straub}, {Straubmeier}, {Sturm}, {Tacconi}, {Tristram}, {Vincent}, {von Fellenberg}, {Wank}, {Waisberg}, {Widmann}, {Wieprecht}, {Wiest}, {Wiezorrek}, {Woillez}, {Yazici}, {Ziegler}, \& {Zins}}]{Gravity:2018}
{GRAVITY Collaboration}, {Abuter}, R., {Amorim}, A., {et~al.} 2018, \bibinfo{title}{{Detection of the gravitational redshift in the orbit of the star S2 near the Galactic centre massive black hole},} \aap, 615, L15, \dodoi{10.1051/0004-6361/201833718}

\bibitem[{C.~J. {Grillmair}(2006){Grillmair}}]{Grillmair:2006}
{Grillmair}, C.~J. 2006, \bibinfo{title}{Detection of a 60{\textdegree}-long Dwarf Galaxy Debris Stream,} \apjl, 645, L37, \dodoi{10.1086/505863}

\bibitem[{C.~R. {Harris} {et~al.}(2020){Harris}, {Millman}, {van der Walt}, {Gommers}, {et~al.}}]{Harris:2020}
{Harris}, C.~R., {Millman}, K.~J., {van der Walt}, S.~J., {Gommers}, R., {et~al.} 2020, \bibinfo{title}{Array programming with NumPy,} Nature, 585, 357, \dodoi{10.1038/s41586-020-2649-2}

\bibitem[{J.~D. {Hunter}(2007){Hunter}}]{Hunter:2007}
{Hunter}, J.~D. 2007, \bibinfo{title}{Matplotlib: A 2D Graphics Environment,} Computing in Science \& Engineering, 9, 90, \dodoi{10.1109/MCSE.2007.55}

\bibitem[{R. {Ibata} {et~al.}(2021){Ibata}, {Malhan}, {Martin}, {et~al.}}]{Ibata:2021}
{Ibata}, R., {Malhan}, K., {Martin}, N., {et~al.} 2021, \bibinfo{title}{Charting the Galactic Acceleration Field. I. A Search for Stellar Streams with Gaia DR2 and EDR3 with Follow-up from ESPaDOnS and UVES,} \apj, 914, 123, \dodoi{10.3847/1538-4357/abfcc2}

\bibitem[{R. {Ibata} {et~al.}(2024){Ibata}, {Malhan}, {Tenachi}, {Ardern-Arentsen}, {Bellazzini}, {Bianchini}, {Bonifacio}, {Caffau}, {Diakogiannis}, {Errani}, {Famaey}, {Ferrone}, {Martin}, {di Matteo}, {Monari}, {Renaud}, {Starkenburg}, {Thomas}, {Viswanathan}, \& {Yuan}}]{Ibata:2024}
{Ibata}, R., {Malhan}, K., {Tenachi}, W., {et~al.} 2024, \bibinfo{title}{{Charting the Galactic Acceleration Field. II. A Global Mass Model of the Milky Way from the STREAMFINDER Atlas of Stellar Streams Detected in Gaia DR3},} \apj, 967, 89, \dodoi{10.3847/1538-4357/ad382d}

\bibitem[{R.~A. {Ibata} {et~al.}(2002){Ibata}, {Lewis}, {Irwin}, \& {Quinn}}]{Ibata:2002}
{Ibata}, R.~A., {Lewis}, G.~F., {Irwin}, M.~J., \& {Quinn}, T. 2002, \bibinfo{title}{{Uncovering cold dark matter halo substructure with tidal streams},} \mnras, 332, 915, \dodoi{10.1046/j.1365-8711.2002.05358.x}

\bibitem[{{\v{Z}}. {Ivezi{\'c}} {et~al.}(2019){Ivezi{\'c}}, {Kahn}, {Tyson}, {Abel}, {Acosta}, {Allsman}, {Alonso}, {AlSayyad}, {Anderson}, {Andrew}, {Angel}, {Angeli}, {Ansari}, {Antilogus}, {Araujo}, {Armstrong}, {Arndt}, {Astier}, {Aubourg}, {Auza}, {Axelrod}, {Bard}, {Barr}, {Barrau}, {Bartlett}, {Bauer}, {Bauman}, {Baumont}, {Bechtol}, {Bechtol}, {Becker}, {Becla}, {Beldica}, {Bellavia}, {Bianco}, {Biswas}, {Blanc}, {Blazek}, {Blandford}, {Bloom}, {Bogart}, {Bond}, {Booth}, {Borgland}, {Borne}, {Bosch}, {Boutigny}, {Brackett}, {Bradshaw}, {Brandt}, {Brown}, {Bullock}, {Burchat}, {Burke}, {Cagnoli}, {Calabrese}, {Callahan}, {Callen}, {Carlin}, {Carlson}, {Chandrasekharan}, {Charles-Emerson}, {Chesley}, {Cheu}, {Chiang}, {Chiang}, {Chirino}, {Chow}, {Ciardi}, {Claver}, {Cohen-Tanugi}, {Cockrum}, {Coles}, {Connolly}, {Cook}, {Cooray}, {Covey}, {Cribbs}, {Cui}, {Cutri}, {Daly}, {Daniel}, {Daruich}, {Daubard}, {Daues}, {Dawson}, {Delgado}, {Dellapenna}, {de Peyster}, {de Val-Borro}, {Digel}, {Doherty},
  {Dubois}, {Dubois-Felsmann}, {Durech}, {Economou}, {Eifler}, {Eracleous}, {Emmons}, {Fausti Neto}, {Ferguson}, {Figueroa}, {Fisher-Levine}, {Focke}, {Foss}, {Frank}, {Freemon}, {Gangler}, {Gawiser}, {Geary}, {Gee}, {Geha}, {Gessner}, {Gibson}, {Gilmore}, {Glanzman}, {Glick}, {Goldina}, {Goldstein}, {Goodenow}, {Graham}, {Gressler}, {Gris}, {Guy}, {Guyonnet}, {Haller}, {Harris}, {Hascall}, {Haupt}, {Hernandez}, {Herrmann}, {Hileman}, {Hoblitt}, {Hodgson}, {Hogan}, {Howard}, {Huang}, {Huffer}, {Ingraham}, {Innes}, {Jacoby}, {Jain}, {Jammes}, {Jee}, {Jenness}, {Jernigan}, {Jevremovi{\'c}}, {Johns}, {Johnson}, {Johnson}, {Jones}, {Juramy-Gilles}, {Juri{\'c}}, {Kalirai}, {Kallivayalil}, {Kalmbach}, {Kantor}, {Karst}, {Kasliwal}, {Kelly}, {Kessler}, {Kinnison}, {Kirkby}, {Knox}, {Kotov}, {Krabbendam}, {Krughoff}, {Kub{\'a}nek}, {Kuczewski}, {Kulkarni}, {Ku}, {Kurita}, {Lage}, {Lambert}, {Lange}, {Langton}, {Le Guillou}, {Levine}, {Liang}, {Lim}, {Lintott}, {Long}, {Lopez}, {Lotz}, {Lupton}, {Lust}, {MacArthur},
  {Mahabal}, {Mandelbaum}, {Markiewicz}, {Marsh}, {Marshall}, {Marshall}, {May}, {McKercher}, {McQueen}, {Meyers}, {Migliore}, {Miller}, \& {Mills}}]{Ivezic:2019}
{Ivezi{\'c}}, {\v{Z}}., {Kahn}, S.~M., {Tyson}, J.~A., {et~al.} 2019, \bibinfo{title}{{LSST: From Science Drivers to Reference Design and Anticipated Data Products},} \apj, 873, 111, \dodoi{10.3847/1538-4357/ab042c}

\bibitem[{K.~V. {Johnston}(1998){Johnston}}]{Johnston:1998}
{Johnston}, K.~V. 1998, \bibinfo{title}{{A Prescription for Building the Milky Way's Halo from Disrupted Satellites},} \apj, 495, 297, \dodoi{10.1086/305273}

\bibitem[{K.~V. {Johnston} {et~al.}(2002){Johnston}, {Spergel}, \& {Haydn}}]{Johnston:2002}
{Johnston}, K.~V., {Spergel}, D.~N., \& {Haydn}, C. 2002, \bibinfo{title}{How Lumpy Is the Milky Way's Dark Matter Halo?} \apj, 570, 656, \dodoi{10.1086/339791}

\bibitem[{K.~V. {Johnston} {et~al.}(1999){Johnston}, {Zhao}, {Spergel}, \& {Hernquist}}]{Johnston:1999}
{Johnston}, K.~V., {Zhao}, H., {Spergel}, D.~N., \& {Hernquist}, L. 1999, \bibinfo{title}{Tidal Streams as Probes of the Galactic Potential,} \apjl, 512, L109, \dodoi{10.1086/311876}

\bibitem[{S.~E. {Koposov} {et~al.}(2019){Koposov}, {Belokurov}, {Li}, {et~al.}}]{Koposov:2019}
{Koposov}, S.~E., {Belokurov}, V., {Li}, T.~S., {et~al.} 2019, \bibinfo{title}{Piercing the Milky Way: an all-sky view of the Orphan Stream,} \mnras, 485, 4726, \dodoi{10.1093/mnras/stz457}

\bibitem[{S.~E. {Koposov} {et~al.}(2014){Koposov}, {Irwin}, {Belokurov}, {et~al.}}]{Koposov:2014}
{Koposov}, S.~E., {Irwin}, M., {Belokurov}, V., {et~al.} 2014, \bibinfo{title}{Discovery of a cold stellar stream in the ATLAS DR1 data,} \mnras, 442, L85, \dodoi{10.1093/mnrasl/slu060}

\bibitem[{S.~E. {Koposov} {et~al.}(2010){Koposov}, {Rix}, \& {Hogg}}]{Koposov:2010}
{Koposov}, S.~E., {Rix}, H.-W., \& {Hogg}, D.~W. 2010, \bibinfo{title}{Constraining the Milky Way Potential with a Six-Dimensional Phase-Space Map of the GD-1 Stellar Stream,} \apj, 712, 260, \dodoi{10.1088/0004-637X/712/1/260}

\bibitem[{D.~R. {Law} \& S.~R. {Majewski}(2010){Law} \& {Majewski}}]{Law:2010}
{Law}, D.~R., \& {Majewski}, S.~R. 2010, \bibinfo{title}{The Sagittarius Dwarf Galaxy: A Model for Evolution in a Triaxial Milky Way Halo,} \apj, 714, 229, \dodoi{10.1088/0004-637X/714/1/229}

\bibitem[{T.~S. {Li} {et~al.}(2016){Li}, {Balbinot}, {Mondrik}, {et~al.}}]{Li:2016}
{Li}, T.~S., {Balbinot}, E., {Mondrik}, N., {et~al.} 2016, \bibinfo{title}{{Discovery of a Stellar Overdensity in Eridanus-Phoenix in the Dark Energy Survey},} \apj, 817, 135, \dodoi{10.3847/0004-637X/817/2/135}

\bibitem[{X.-Y. {Li} {et~al.}(2023){Li}, {Huang}, {Liu}, {Beers}, \& {Zhang}}]{Li:2023}
{Li}, X.-Y., {Huang}, Y., {Liu}, G.-C., {Beers}, T.~C., \& {Zhang}, H.-W. 2023, \bibinfo{title}{Photometric Metallicity and Distance Estimates for $\sim$136,000 RR Lyrae Stars from Gaia Data Release 3,} \apj, 944, 88, \dodoi{10.3847/1538-4357/acadd5}

\bibitem[{L. {Lindegren} {et~al.}(2021){Lindegren}, {Klioner}, {Hern{\'a}ndez}, {et~al.}}]{Lindegren:2021}
{Lindegren}, L., {Klioner}, S.~A., {Hern{\'a}ndez}, J., {et~al.} 2021, \bibinfo{title}{Gaia Early Data Release 3. The astrometric solution,} \aap, 649, A2, \dodoi{10.1051/0004-6361/202039709}

\bibitem[{K. {Malhan} {et~al.}(2018){Malhan}, {Ibata}, \& {Martin}}]{Malhan:2018b}
{Malhan}, K., {Ibata}, R.~A., \& {Martin}, N.~F. 2018, \bibinfo{title}{Ghostly tributaries to the Milky Way: charting the halo's stellar streams with the Gaia DR2 catalogue,} \mnras, 481, 3442, \dodoi{10.1093/mnras/sty2474}

\bibitem[{K. {Malhan} {et~al.}(2022){Malhan}, {Ibata}, {Sharma}, {Famaey}, {Bellazzini}, {Carlberg}, {D'Souza}, {Yuan}, {Martin}, \& {Thomas}}]{Malhan:2022}
{Malhan}, K., {Ibata}, R.~A., {Sharma}, S., {et~al.} 2022, \bibinfo{title}{{The Global Dynamical Atlas of the Milky Way Mergers: Constraints from Gaia EDR3-based Orbits of Globular Clusters, Stellar Streams, and Satellite Galaxies},} \apj, 926, 107.
\newblock \doarXiv{2202.07660}

\bibitem[{C. {Mateu}(2023){Mateu}}]{Mateu:2023}
{Mateu}, C. 2023, \bibinfo{title}{galstreams: A library of Milky Way stellar stream footprints and tracks,} \mnras, 520, 5225, \dodoi{10.1093/mnras/stad321}

\bibitem[{P.~J. {McMillan}(2017){McMillan}}]{McMillan:2017}
{McMillan}, P.~J. 2017, \bibinfo{title}{The mass distribution and gravitational potential of the Milky Way,} \mnras, 465, 76, \dodoi{10.1093/mnras/stw2759}

\bibitem[{E. {Morganson} {et~al.}(2018){Morganson}, {Gruendl}, {Menanteau}, {et~al.}}]{Morganson:2018}
{Morganson}, E., {Gruendl}, R.~A., {Menanteau}, F., {et~al.} 2018, \bibinfo{title}{The Dark Energy Survey Image Processing Pipeline,} \pasp, 130, 074501, \dodoi{10.1088/1538-3873/aab4ef}

\bibitem[{H.~J. {Newberg} \& J.~L. {Carlin}(2016){Newberg} \& {Carlin}}]{Newberg:2016}
{Newberg}, H.~J., \& {Carlin}, J.~L., eds. 2016, Astrophysics and Space Science Library, Vol. 420, Tidal Streams in the Local Group and Beyond: Observations and Implications (Springer), \dodoi{10.1007/978-3-319-19336-6}

\bibitem[{D.~L. {Nidever}(2024){Nidever}}]{Nidever:2024}
{Nidever}, D.~L. 2024, \bibinfo{title}{{Discovery of a split stellar stream in the periphery of the Small Magellanic Cloud},} \mnras, 533, 3238, \dodoi{10.1093/mnras/stae1783}

\bibitem[{M. {Odenkirchen} {et~al.}(2001){Odenkirchen}, {Grebel}, {Rockosi}, {et~al.}}]{Odenkirchen:2001}
{Odenkirchen}, M., {Grebel}, E.~K., {Rockosi}, C.~M., {et~al.} 2001, \bibinfo{title}{Detection of Massive Tidal Tails around the Globular Cluster Palomar 5 with Sloan Digital Sky Survey Commissioning Data,} \apjl, 548, L165, \dodoi{10.1086/319095}

\bibitem[{J.~M. {Patrick} {et~al.}(2022){Patrick}, {Koposov}, \& {Walker}}]{Patrick:2022}
{Patrick}, J.~M., {Koposov}, S.~E., \& {Walker}, M.~G. 2022, \bibinfo{title}{{Uniform modelling of the stellar density of thirteen tidal streams within the Galactic halo},} MNRAS, 514, 1757, \dodoi{10.1093/mnras/stac1478}

\bibitem[{A.~M. {Price-Whelan}(2017){Price-Whelan}}]{Price-Whelan:2017}
{Price-Whelan}, A.~M. 2017, \bibinfo{title}{{Gala: A Python package for galactic dynamics},} The Journal of Open Source Software, 2, 388, \dodoi{10.21105/joss.00388}

\bibitem[{A.~M. {Price-Whelan} \& A. {Bonaca}(2018){Price-Whelan} \& {Bonaca}}]{Price-Whelan:2018}
{Price-Whelan}, A.~M., \& {Bonaca}, A. 2018, \bibinfo{title}{Off the Beaten Path: Gaia Reveals GD-1 Stars outside of the Main Stream,} \apjl, 863, L20, \dodoi{10.3847/2041-8213/aad7b5}

\bibitem[{A.~H. {Riley} {et~al.}(2026){Riley}, {Shipp}, {Monzon}, {Arora}, {Dropulic}, {Thoron}, {Agertz}, \& {Roca-F{\`a}brega}}]{Riley:2026}
{Riley}, A.~H., {Shipp}, N., {Monzon}, J.~S., {et~al.} 2026, \bibinfo{title}{{Simulations agree: the Milky Way's satellites are disrupting},} arXiv e-prints, arXiv:2610.37328, \dodoi{10.48550/arXiv.2610.37328}

\bibitem[{A.~H. {Riley} {et~al.}(2025){Riley}, {Shipp}, {Simpson}, {Bieri}, {Fattahi}, {Brown}, {Oman}, {Fragkoudi}, {G{\'o}mez}, {Grand}, \& {Marinacci}}]{Riley:2025}
{Riley}, A.~H., {Shipp}, N., {Simpson}, C.~M., {et~al.} 2025, \bibinfo{title}{{Auriga Streams ─ I: disrupting satellites surrounding Milky Way-mass haloes at multiple resolutions},} \mnras, 542, 2443, \dodoi{10.1093/mnras/staf1350}

\bibitem[{C.~M. {Rockosi} {et~al.}(2002){Rockosi}, {Odenkirchen}, {Grebel}, {Dehnen}, {Cudworth}, {Gunn}, {York}, {Brinkmann}, {Hennessy}, \& {Ivezi{\'c}}}]{Rockosi:2002}
{Rockosi}, C.~M., {Odenkirchen}, M., {Grebel}, E.~K., {et~al.} 2002, \bibinfo{title}{{A Matched-Filter Analysis of the Tidal Tails of the Globular Cluster Palomar 5},} \aj, 124, 349, \dodoi{10.1086/340957}

\bibitem[{D.~J. {Schlegel} {et~al.}(1998){Schlegel}, {Finkbeiner}, \& {Davis}}]{Schlegel:1998}
{Schlegel}, D.~J., {Finkbeiner}, D.~P., \& {Davis}, M. 1998, \bibinfo{title}{{Maps of Dust Infrared Emission for Use in Estimation of Reddening and Cosmic Microwave Background Radiation Foregrounds},} \apj, 500, 525, \dodoi{10.1086/305772}

\bibitem[{T. {Shanks} {et~al.}(2015){Shanks}, {Metcalfe}, {Chehade}, {et~al.}}]{Shanks:2015}
{Shanks}, T., {Metcalfe}, N., {Chehade}, B., {et~al.} 2015, \bibinfo{title}{The VLT Survey Telescope ATLAS,} \mnras, 451, 4238, \dodoi{10.1093/mnras/stv1130}

\bibitem[{N. {Shipp} {et~al.}(2021){Shipp}, {Erkal}, {Drlica-Wagner}, {et~al.}}]{Shipp:2021}
{Shipp}, N., {Erkal}, D., {Drlica-Wagner}, A., {et~al.} 2021, \bibinfo{title}{Measuring the Mass of the Large Magellanic Cloud with Stellar Streams Observed by S$^5$,} \apj, 923, 149, \dodoi{10.3847/1538-4357/ac2e93}

\bibitem[{N. {Shipp} {et~al.}(2019){Shipp}, {Li}, {Pace}, {et~al.}}]{Shipp:2019}
{Shipp}, N., {Li}, T.~S., {Pace}, A.~B., {et~al.} 2019, \bibinfo{title}{Proper Motions of Stellar Streams Discovered in the Dark Energy Survey,} \apj, 885, 3, \dodoi{10.3847/1538-4357/ab44bf}

\bibitem[{N. {Shipp} {et~al.}(2018){Shipp}, {Drlica-Wagner}, {Balbinot}, {Ferguson}, {Erkal}, {Li}, {Bechtol}, {Belokurov}, {Buncher}, {Carollo}, {Carrasco Kind}, {Kuehn}, {Marshall}, {Pace}, {Rykoff}, {Sevilla-Noarbe}, {Sheldon}, {Strigari}, {Vivas}, {Yanny}, {Zenteno}, {Abbott}, {Abdalla}, {Allam}, {Avila}, {Bertin}, {Brooks}, {Burke}, {Carretero}, {Castander}, {Cawthon}, {Crocce}, {Cunha}, {D'Andrea}, {da Costa}, {Davis}, {De Vicente}, {Desai}, {Diehl}, {Doel}, {Evrard}, {Flaugher}, {Fosalba}, {Frieman}, {Garc{\'\i}a-Bellido}, {Gaztanaga}, {Gerdes}, {Gruen}, {Gruendl}, {Gschwend}, {Gutierrez}, {Hartley}, {Honscheid}, {Hoyle}, {James}, {Johnson}, {Krause}, {Kuropatkin}, {Lahav}, {Lin}, {Maia}, {March}, {Martini}, {Menanteau}, {Miller}, {Miquel}, {Nichol}, {Plazas}, {Romer}, {Sako}, {Sanchez}, {Santiago}, {Scarpine}, {Schindler}, {Schubnell}, {Smith}, {Smith}, {Sobreira}, {Suchyta}, {Swanson}, {Tarle}, {Thomas}, {Tucker}, {Walker}, {Wechsler}, \& {DES Collaboration}}]{Shipp:2018}
{Shipp}, N., {Drlica-Wagner}, A., {Balbinot}, E., {et~al.} 2018, \bibinfo{title}{{Stellar Streams Discovered in the Dark Energy Survey},} \apj, 862, 114, \dodoi{10.3847/1538-4357/aacdab}

\bibitem[{N. {Shipp} {et~al.}(2023){Shipp}, {Panithanpaisal}, {Necib}, {Sanderson}, {Erkal}, {Li}, {Santistevan}, {Wetzel}, {Cullinane}, {Ji}, {Koposov}, {Kuehn}, {Lewis}, {Pace}, {Zucker}, {Bland-Hawthorn}, {Cunningham}, {Kim}, {Lilleengen}, {Moreno}, {Sharma}, {S Collaboration}, \& {FIRE Collaboration}}]{Shipp:2023}
{Shipp}, N., {Panithanpaisal}, N., {Necib}, L., {et~al.} 2023, \bibinfo{title}{{Streams on FIRE: Populations of Detectable Stellar Streams in the Milky Way and FIRE},} \apj, 949, 44, \dodoi{10.3847/1538-4357/acc582}

\bibitem[{N. {Shipp} {et~al.}(2025){Shipp}, {Riley}, {Simpson}, {Bieri}, {Necib}, {Arora}, {Fragkoudi}, {G{\'o}mez}, {Grand}, \& {Marinacci}}]{Shipp:2025}
{Shipp}, N., {Riley}, A.~H., {Simpson}, C.~M., {et~al.} 2025, \bibinfo{title}{{Auriga Streams II: orbital properties of tidally disrupting satellites of Milky Way-mass galaxies},} \mnras, 542, 1109, \dodoi{10.1093/mnras/staf1283}

\bibitem[{D. {Spergel} {et~al.}(2015){Spergel}, {Gehrels}, {Baltay}, {Bennett}, {Breckinridge}, {Donahue}, {Dressler}, {Gaudi}, {Greene}, {Guyon}, {Hirata}, {Kalirai}, {Kasdin}, {Macintosh}, {Moos}, {Perlmutter}, {Postman}, {Rauscher}, {Rhodes}, {Wang}, {Weinberg}, {Benford}, {Hudson}, {Jeong}, {Mellier}, {Traub}, {Yamada}, {Capak}, {Colbert}, {Masters}, {Penny}, {Savransky}, {Stern}, {Zimmerman}, {Barry}, {Bartusek}, {Carpenter}, {Cheng}, {Content}, {Dekens}, {Demers}, {Grady}, {Jackson}, {Kuan}, {Kruk}, {Melton}, {Nemati}, {Parvin}, {Poberezhskiy}, {Peddie}, {Ruffa}, {Wallace}, {Whipple}, {Wollack}, \& {Zhao}}]{Spergel:2015}
{Spergel}, D., {Gehrels}, N., {Baltay}, C., {et~al.} 2015, \bibinfo{title}{{Wide-Field InfrarRed Survey Telescope-Astrophysics Focused Telescope Assets WFIRST-AFTA 2015 Report},} arXiv e-prints, arXiv:1503.03757, \dodoi{10.48550/arXiv.1503.03757}

\bibitem[{C.~Y. {Tan} {et~al.}(2026{\natexlab{a}}){Tan}, {Cerny}, {Pace}, {Sharp}, {Overdeck}, {et~al.}}]{Tan:2026b}
{Tan}, C.~Y., {Cerny}, W., {Pace}, A.~B., {et~al.} 2026{\natexlab{a}}, \bibinfo{title}{{Ultra-faint Milky Way Satellites Discovered in Carina, Phoenix, and Telescopium with DELVE Data Release 3},} \apj, 1000, 46, \dodoi{10.3847/1538-4357/ae43e2}

\bibitem[{C.~Y. {Tan} {et~al.}(2026{\natexlab{b}}){Tan}, {Drlica-Wagner}, {Pace}, {et~al.}}]{Tan:2026a}
{Tan}, C.~Y., {Drlica-Wagner}, A., {Pace}, A.~B., {et~al.} 2026{\natexlab{b}}, \bibinfo{title}{{DELVE Milky Way Satellite Galaxy Census. I. Satellite Population and Survey Selection Function in DES, DELVE, and Pan-STARRS},} \apj, 1000, 87, \dodoi{10.3847/1538-4357/ae4479}

\bibitem[{K. {Tavangar} {et~al.}(2022){Tavangar}, {Ferguson}, {Shipp}, {Drlica-Wagner}, {Koposov}, {et~al.}}]{Tavangar:2022}
{Tavangar}, K., {Ferguson}, P., {Shipp}, N., {et~al.} 2022, \bibinfo{title}{{From the Fire: A Deeper Look at the Phoenix Stream},} \apj, 925, 118, \dodoi{10.3847/1538-4357/ac399b}

\bibitem[{E. {Vasiliev}(2019){Vasiliev}}]{Vasiliev:2019}
{Vasiliev}, E. 2019, \bibinfo{title}{{AGAMA: action-based galaxy modelling architecture},} \mnras, 482, 1525, \dodoi{10.1093/mnras/sty2672}

\bibitem[{E. {Vasiliev} {et~al.}(2021){Vasiliev}, {Belokurov}, \& {Erkal}}]{Vasiliev:2021}
{Vasiliev}, E., {Belokurov}, V., \& {Erkal}, D. 2021, \bibinfo{title}{{Tango for three: Sagittarius, LMC, and the Milky Way},} \mnras, 501, 2279, \dodoi{10.1093/mnras/staa3673}

\bibitem[{D.~G. {York} {et~al.}(2000){York}, {Adelman}, {Anderson}, {et~al.}}]{York:2000}
{York}, D.~G., {Adelman}, J., {Anderson}, Jr., J.~E., {et~al.} 2000, \bibinfo{title}{The Sloan Digital Sky Survey: Technical Summary,} \aj, 120, 1579, \dodoi{10.1086/301513}

\bibitem[{A. {Zonca} {et~al.}(2019){Zonca}, {Singer}, {Lenz}, {Reinecke}, {Rosset}, {Hivon}, \& {Gorski}}]{Zonca:2019}
{Zonca}, A., {Singer}, L.~P., {Lenz}, D., {et~al.} 2019, \bibinfo{title}{healpy: equal area pixelization and spherical harmonics transforms for data on the sphere in Python,} Journal of Open Source Software, 4, 1298, \dodoi{10.21105/joss.01298}

\end{thebibliography}
\bibliographystyle{aasjournalv7}

\end{document}